\documentclass[pdflatex,sn-mathphys-num]{sn-jnl}

\usepackage{graphicx}
\usepackage{multirow}
\usepackage{amsmath,amssymb,amsfonts}
\usepackage{amsthm}
\usepackage{mathrsfs}
\usepackage[title]{appendix}
\usepackage{xcolor}
\usepackage{textcomp}
\usepackage{manyfoot}
\usepackage{booktabs}
\usepackage{array}
\newcolumntype{L}[1]{>{\raggedright\arraybackslash}p{#1}}

\usepackage{geometry}
\newcommand{\Bmag}{|\mathbf{B}|}
\newcommand{\UT}{\,UT}

\begin{document}

\title[Validating an MS solitary-structure framework in the solar wind]{From the Magnetosheath to L1: Identifying Magnetosonic Solitary Structures in the Solar Wind}

\author*[1]{\fnm{Murchana} \sur{Khusroo}}\email{dr.mkhusroo@gmail.com}
\author[1]{\fnm{Barun} \sur{Singh}}
\author[2]{\fnm{Kalyan} \sur{Shandilya}}

\affil*[1]{\orgdiv{Department of Physics}, \orgname{University of Science and Technology Meghalaya}, \orgaddress{\city{Ri-Bhoi}, \postcode{793101}, \state{Meghalaya}, \country{India}}}
\affil[2]{\orgdiv{Department of Physics}, \orgname{Gauhati University}, \orgaddress{\city{Guwahati}, \postcode{781014}, \state{Assam}, \country{India}}}

%% ---------------------------------------------------------------------------
\abstract{A multi-diagnostic framework for identifying magnetosonic (MS) solitary structures was recently developed and validated with Cluster II observations in the near-Earth magnetosheath. Here it is validated in solar-wind plasma, using single-spacecraft WIND data at L1 with thresholds adapted to the instruments and to solar-wind conditions. The test case is the sheath of the interplanetary coronal mass ejection (ICME) that drove the intense geomagnetic storm of 19--20 January 2026 (minimum Dst $-236$\,nT). Just behind an oblique shock ($\theta_{Bn}\approx65$--$70^\circ$), in a window where the plasma $\beta$ is below unity, the framework identifies an aperiodic train of seven large-amplitude compressive pulses. Their localised wavelet power exceeds that of all 200 phase-randomised surrogates with the same spectrum and amplitude distribution ($p=0.005$), so they are not reproduced by random-phase fluctuations, and four of them individually exceed the 95th percentile of the surrogate pulses. Four of the seven pulses compress the field along the local mean field, the field shows no coherent rotation, the spectrum steepens at ion scales, and both plasma spectra with a reliable anisotropy are mirror-stable. Applied in the same way, the framework rejects the upstream solar wind and the magnetic ejecta and finds few compressive pulses in two high-$\beta$ sheath windows; in a third, field-aligned compressions cannot be separated from mirror modes, so inside the sheath the plasma criterion decides the classification. The observations are consistent with MS solitary structures in an ICME sheath at L1 and indicate that the framework can be transferred to the solar wind. The pulse-scale density test could not be made with the 92-s plasma cadence, which motivates high-cadence, multi-point measurements on future heliospheric missions.}


\maketitle

%% ===========================================================================
\section{Introduction}\label{sec:intro}
%% ==========================================================================

Solitary waves, often called \textit{solitons}, are localised nonlinear structures in which wave steepening is balanced by dispersion, so that they keep their shape as they propagate \cite{Chen1984}. Their importance lies in how they transfer energy between fields and particles. Theoretical studies, carried out mostly for the magnetosphere, have examined their role in plasma heating and particle acceleration \cite{Stasiewicz2006,Stasiewicz2007,stasiewicz2008}. Two-fluid soliton solutions form convergent and divergent electric-field structures with potentials and dimensions similar to those observed in the auroral regions \cite{stasiewicz2008, Khusroo2015}, and the electric fields of nonlinear magnetosonic (MS) waves can account for the acceleration of auroral particles \cite{Stasiewicz2007}. Extended to the Sun, the same models show that dissipative Alfv\'en solitons convert electromagnetic energy flux into particle kinetic energy, accelerating electrons and ions to hundreds of keV, and propose them as a mechanism of coronal heating \cite{Stasiewicz2006}; nonlinear MS waves can likewise accelerate the particles responsible for solar X-ray emission \cite{Stasiewicz2007}. Observations in the magnetosphere support this picture. Electrostatic solitary waves and related time-domain structures are found throughout the magnetotail, magnetosheath, auroral zone and radiation belts \cite{Matsumoto1994,Pickett2021,Lakhina2021}, where their parallel electric fields contribute to the acceleration of radiation-belt electrons \cite{mozer2015}, and the temperature anisotropy of the plasma plays a significant role in governing their structure and shape \cite{Khusroo2015}. Fast MS waves accelerate electrons from $\sim$10\,keV to a few MeV in the outer radiation belt \cite{horne2007}, and at the bow shock, which forms by the steepening of MS waves, compression-driven instabilities heat ions and electrons and accelerate ions to hundreds of keV \cite{stasiewicz2022}.

MS solitary structures are the compressive members of this family and appear as isolated compressions or depressions of the magnetic field strength. Their formation is described by two-fluid, Hall-MHD theory: a large-amplitude magnetosonic compression, which would steepen into a shock in ideal MHD, is balanced by the dispersion introduced by the Hall term at scales approaching the ion inertial length $\lambda_i$ \cite{Stasiewicz2003,Stasiewicz2004}. Stasiewicz obtained one-dimensional stationary solutions of the Hall-MHD equations with anisotropic ion pressure in the frame of the structure. These solutions are large-amplitude solitons and soliton trains, appearing either as increases of the field and density by factors of 2--5 or as field depressions of 50--80\%, depending on the Mach number, the propagation angle and $\beta$ \cite{Stasiewicz2004}; mirror-mode-like trains arise as their low-Mach-number limit \cite{stasiewicz2004grl,stasiewicz2009}. Khusroo \& Bora \cite{Bora2019} included finite-Larmor-radius (FLR) effects through the electron-pressure term of the generalised Ohm's law and showed that, whereas the Hall-MHD structure equations admit a continuous family of periodic orbits, the FLR system has no limit cycle; its solution is an aperiodic train of MS solitons with non-constant amplitudes, consistent with the aperiodic magnetic pulses observed by Cluster in the magnetosphere. The amplitude, width and speed of MS solitary structures are thus set by ion inertia, plasma $\beta$, the pressure anisotropy and the ion Larmor radius. These structures are also relevant to space weather, which is governed by solar plasma activity: the solar wind, coronal mass ejections (CMEs), their interplanetary counterparts (ICMEs) and other solar transients shape the inner heliosphere and, with it, the conditions that drive space weather at Earth \cite{schwenn2006,kilpua2017}. A fast ICME typically consists of a leading fast-forward shock, the driving magnetic ejecta, often a flux rope with a strong, smoothly rotating field and an abnormally low proton temperature, and, between the two, the sheath \cite{kilpua2017,RICHARDSON2011,richardsoncane1995}. The sheath is made of solar-wind plasma that has been compressed and heated at the shock and piled up ahead of the ejecta, and it is denser, hotter and more turbulent than the ambient wind, with an enhanced, highly variable field \cite{kilpua2017}. ICME sheaths and ejecta drive practically all intense geomagnetic storms \cite{kilpua2017,tsurutani1988}, and the field and dynamic-pressure fluctuations in sheaths are important drivers of magnetospheric activity \cite{kilpua2013}. In Cluster II data, MS solitary structures appeared predominantly before the storm main phase and were proposed as possible precursors \cite{khusroo2026}, which makes their detection upstream at L1 of direct interest for space-weather monitoring.

The solar wind is a weakly collisional to collisionless plasma, in which most phenomena are governed by the interaction of particles with electromagnetic fields rather than by collisions \cite{marsch2006,verscharen2019}. Its behaviour on scales larger than the ion kinetic scales is nevertheless widely described by fluid models such as MHD and Hall-MHD, with suitable closures for the pressure, while kinetic descriptions resolve the particle distributions and the processes at and below these scales; in observational studies the two approaches complement each other \cite{marsch2006,verscharen2019}. Within this picture, the solar wind has so far been studied mostly from the perspective of turbulence and waves \cite{brunocarbone2013,alexandrova2013,verscharen2019}, and coherent solitary structures have received much less attention \cite{perrone2016,yang2025}. Some of the main open problems in solar-wind research, namely how the plasma is heated non-uniformly, how particles are accelerated and how energy is exchanged between waves and particles \cite{verscharen2019}, involve the same transfer of energy between fields and particles in which solitary structures take part. MS solitary structures may therefore contribute to these processes alongside the turbulent cascade and the waves already considered. They also link the two descriptions: they are modelled as fluid (Hall-MHD) structures with FLR effects \cite{Bora2019}, whereas the plasma measurements used to test them, such as the temperature anisotropy, reflect the kinetic properties of the ion distribution. Assessing their contribution requires the structures first to be identified reliably, and ultimately requires plasma instruments with high cadence to resolve them in interplanetary space (Sect.~\ref{sec:future}).

Identifying MS solitary structures is not straightforward, because compressive pulses have a well-established alternative interpretation as mirror modes. These grow when $T_\perp/T_\parallel>1+1/\beta_\perp$ \cite{hasegawa1969} and are usually regarded as non-propagating \cite{southwood1993}. Using Cluster, Stasiewicz et al.\ first reported slow MS solitons at the magnetopause boundary layer, as field depressions of up to 85\% a few $\lambda_i$ wide in a plasma with $\beta\approx0.25$; with only two spacecraft, however, their speed relative to the plasma could only be estimated \cite{Stasiewicz2003}. A Hall-MHD model with anisotropic pressure, verified for $\beta=0.1$--10, then reproduced magnetosheath solitons moving at 10--20\,km\,s$^{-1}$ relative to the plasma \cite{Stasiewicz2004}, as well as mirror-mode trains at $\beta\approx10$, which were reinterpreted as the low-Mach-number limit of the model \cite{stasiewicz2004grl}. This reinterpretation was challenged. Pokhotelov et al.\ questioned whether Hall-MHD is valid at high $\beta$ \cite{pokhotelov2005,hau2005,stasiewicz2005reply}, where the ion gyroradius exceeds the inertial length ($r_i=\sqrt{\beta_{i\perp}}\,\lambda_i$) \cite{stasiewicz2009}, and Passot \& Sulem pointed out that velocity information is needed to separate the two modes \cite{passot2006}. Multi-spacecraft timing later showed that such structures do propagate, at up to 43\,km\,s$^{-1}$ relative to the plasma, although in a mirror-unstable plasma with $\beta_\perp\approx7$--11 \cite{stasiewicz2009}. Khusroo \& Bora \cite{Bora2019} showed that FLR effects produce aperiodic MS soliton trains, which explains the aperiodic magnetic pulses seen in the magnetosphere, and reproduced a Cluster train at $\beta\approx20$ with $M_A\approx0.2$ obtained from timing. In all these cases the evidence rests on propagation and model fits in plasmas where the mirror instability could also operate. The same ambiguity exists in ICME sheaths, where mirror modes are common but occur almost exclusively as dips in mirror-stable plasma \cite{alalahti2018}.

Because no single diagnostic can separate MS solitary structures from these alternatives, Khusroo \& Yimnasangla \cite{khusroo2026} developed a multi-diagnostic observational framework to detect them in space plasmas. It combines an objective candidate selection with pulse morphology, magnetic compressibility, minimum variance analysis (MVA), wavelet and spectral diagnostics and plasma parameters, together with quantitative tests against mirror modes, magnetic holes and flux ropes. It was validated on two storm-time intervals observed by Cluster II in the dayside magnetosheath, one in Solar Cycle 24 and one in Solar Cycle 25, in which the MS solitary structures occurred in mirror-stable plasma \cite{khusroo2026}. Magnetospheric missions are well suited to such studies, because they combine multi-point spacecraft measurements with plasma instruments fast enough to resolve individual structures \cite{pollock2016}. The solar wind is harder: most monitors are single spacecraft whose plasma measurements are much slower than their magnetometers, so structures lasting only seconds cannot be resolved in the plasma data \cite{ogilvie1995,kasper2006}. Whether the framework still works under these conditions was left open \cite{khusroo2026}.

The novelty of this work lies in validating the multi-diagnostic framework of \cite{khusroo2026}, developed with Cluster II in the near-Earth magnetosheath, in solar-wind plasma, where it has not previously been applied. The validation uses single-spacecraft WIND data at L1, with the framework's thresholds adapted to solar-wind conditions. It also adds two checks that the original study did not include: control intervals that the framework should reject, and a surrogate-data null test that separates coherent structures from chance peaks of turbulence. The sheath of the ICME that drove the intense storm of 19--20 January 2026 serves as the test case, because it contains a window where $\beta<1$ and the plasma is mirror-stable, so the plasma state itself argues against the mirror-mode interpretation of compressive pulses. The paper is organised as follows. Section~\ref{sec:framework} introduces the framework and explains how each of its elements was adapted to WIND data, and Sect.~\ref{sec:event} describes the storm and how the analysis window was chosen. The framework is then applied step by step in Sect.~\ref{sec:application}, where it is also tested against control intervals and surrogate data and its results are compared with those from Cluster. Section~\ref{sec:disc} discusses what the solar-wind test reveals about the framework and how the results compare with earlier observations, and Sect.~\ref{sec:future} looks ahead to what future heliospheric missions could add. Section~\ref{sec:concl} closes with a summary.

%% ===========================================================================
\section{The framework and its transfer to the solar wind}\label{sec:framework}
%% ===========================================================================

\subsection{Summary of the framework}\label{sec:fw}

The framework \cite{khusroo2026} works in three stages; for brevity its diagnostics are labelled D1--D4 and its tests T1--T3.

\textbf{Stage 1 -- candidate selection.} Local maxima of $\Bmag$ are first picked out with a minimum prominence of 0.5\,nT and a minimum spacing of 2.25\,s (criterion a). For each one, the full width at half maximum (FWHM) $\Delta t$ and a local background $B_{\rm bg}$ are measured, where $B_{\rm bg}$ is the median of $\Bmag$ within $\pm4.5$\,s of the peak, leaving out $\pm1.125$\,s around every detected peak. A candidate is kept when $\Delta B/B_{\rm bg}>0$ and
\begin{equation}
1\le\frac{\Delta t}{T_{ci}}\le30,\qquad T_{ci}=\frac{2\pi m_i}{e\,\Bmag_{\rm bg}}
\label{eq:stage1}
\end{equation}
where $T_{ci}$ is the corresponding local ion gyroperiod, $m_i$ is the ion mass and $e$ is the electron charge (criterion b).

\textbf{Stage 2 -- multi-diagnostic analysis.} Each candidate is then examined with four diagnostics: pulse morphology and localised wavelet power (D1); magnetic compressibility and polarisation from MVA, requiring bounded, non-elliptical hodograms (D2); the power spectral density (PSD), which must be broadband and described by power-law slopes without narrowband spectral peaks (D3); and the plasma parameters, which set the ion scales against which pulse sizes are compared (D4).

\textbf{Stage 3 -- discrimination.} Finally, three tests separate MS solitary structures from the alternatives. The first (T1) is the linear mirror-instability threshold \cite{hasegawa1969,southwood1993,tsurutani2011},
\begin{equation}
\beta_\perp\left(\frac{T_\perp}{T_\parallel}-1\right)>1 .
\label{eq:mirror}
\end{equation}
The second (T2) is the correlation between $\Bmag$ and density, which is strongly negative for mirror modes, whereas the two co-vary in MS solitary structures. The third (T3) is a hodogram rotation-coherence ratio, the net rotation angle of $\mathbf B$ in the $L$--$M$ plane divided by its total angular path, which is near 1 for a coherently rotating flux rope and near 0 for an oscillating field.
All other symbols have their usual meanings \cite{khusroo2026}.
\subsection{Transfer to WIND at L1}\label{sec:transfer}

Table~\ref{tab:transfer} shows how each element was implemented for WIND. The Stage 1 thresholds were adapted to the WIND magnetometer and to the solar-wind sheath in four ways. The minimum prominence was raised from 0.5 to 1\,nT; both values are far above the MFI noise level ($\approx$0.02\,nT r.m.s.\ over 0--5\,Hz), but the higher one suppresses the small ripples of a sheath whose fluctuations are several times larger than in the Cluster intervals. The minimum FWHM was set to 1.5\,s, about 16 MFI samples and roughly one proton gyroperiod in C1 ($T_{ci}=1.2$--1.5\,s), which is the lower bound $\Delta t/T_{ci}\ge1$ of Eq.~(\ref{eq:stage1}) written in seconds. Instead of a minimum spacing, adjacent maxima that belong to one structure are merged (Sect.~\ref{sec:cwt}), which likewise prevents one pulse from being counted several times. Finally, candidates must carry significant localised wavelet power relative to the sheath's own turbulence (Sect.~\ref{sec:cwt}).
These thresholds were fixed before the controls were examined, and they were applied in exactly the same way to every window and to every surrogate. Two elements could not be applied as in \cite{khusroo2026}. In the Cluster study T2 was already an interval-averaged correlation, because the $\approx$8.3-s CIS cadence is comparable to the pulse durations. With the 92-s SWE cadence only three spectra fall inside the analysis window, so not even this interval average is possible within C1, and T2 was evaluated over the sheath instead. The electron-scale comparison of \cite{khusroo2026} was not repeated, because MS solitary structures are governed by ion-scale physics and the WIND pulses lie far above electron scales (Sect.~\ref{sec:ionscale}). On the other hand, two tests that were not part of \cite{khusroo2026} were added: control windows and a surrogate-data null test (Sect.~\ref{sec:controls_method}). Every step of the analysis code is listed with its parameters, in the order in which it is applied, in Appendix~\ref{app:pipeline}, and the equations of each diagnostic are given with their sources in Appendix~\ref{app:equations}.

\begin{table}[!t]
\caption{Elements of the framework \cite{khusroo2026}, their Cluster II implementation, and their implementation with WIND at L1.}
\label{tab:transfer}
\centering
\footnotesize
\begin{tabular}{@{}L{0.17\textwidth}L{0.29\textwidth}L{0.31\textwidth}L{0.15\textwidth}@{}}
\toprule
Element & Cluster II (magnetosheath) & WIND (solar wind, L1) & Status \\
\midrule
Field data & FGM, 22.22\,Hz & MFI H2, 10.87\,Hz & --- \\
Stage 1 (a) & Prominence $\ge0.5$\,nT; spacing 2.25\,s & Prominence $\ge1$\,nT; adjacent maxima merged & Adapted \\
Stage 1 (b) & $1\le\Delta t/T_{ci}\le30$ (local $B_{\rm bg}$) & FWHM $\ge1.5$\,s ($\approx1\,T_{ci}$ in C1) & Adapted \\
D1 Wavelet & Morlet CWT of $\Bmag$ & Mexican-hat CWT; 95\% significance against the sheath background & Refined \\
D2 MVA & Interval MVA & Interval and pulse-by-pulse MVA & Extended \\
D3 PSD & Welch PSD; slopes fitted over fixed bands (0.01--0.3 and 0.3--5\,Hz) & Welch PSD; broken power law with fitted break, BIC test & Refined \\
D4 Plasma & CIS ions ($\approx$8.3\,s); PEACE electrons & SWE ions (92\,s) & Adapted \\
T1 Mirror threshold & CIS $\beta_\perp$, anisotropy & SWE $\beta_\perp$, anisotropy & Unchanged \\
T2 $\Bmag$--density & CIS density; interval-averaged & SWE density (92\,s); sheath-averaged & Adapted \\
T3 Rotation coherence & FGM, MVA frame & MFI, MVA frame & Unchanged \\
Electron scales & PEACE & --- & Not applied \\
\botrule
\end{tabular}
\end{table}

\subsection{Ion-scale physics and the omission of electron scales}\label{sec:ionscale}

On scales much larger than the Debye length, a collisionless plasma can be described as two interpenetrating, charged fluids, one of ions and one of electrons, each with its own continuity and momentum equations and coupled to the other through the electric and magnetic fields \cite{Chen1984,baumjohann1996}. With quasi-neutrality ($n_i\simeq n_e\equiv N$) and $m_e\ll m_i$, the mass density, bulk velocity and current reduce to $\rho\simeq Nm_i$, $\mathbf v\simeq\mathbf v_i$ and $\mathbf J=eN(\mathbf v_i-\mathbf v_e)$. The plasma is then described by the Hall-MHD equations with the FLR effect used by Khusroo \& Bora \cite{Bora2019},
\begin{align}
&\frac{\partial\rho}{\partial t}+\nabla\cdot(\rho\mathbf v)=0,\label{eq:cont}\\
&\rho\frac{d\mathbf v}{dt}=\mathbf J\times\mathbf B-\nabla\cdot\mathsf P,\label{eq:mom}\\
&\mathbf E+\mathbf v\times\mathbf B=\frac{1}{eN}\left(\mathbf J\times\mathbf B-\nabla p_e\right),\label{eq:ohm}
\end{align}
where $\mathsf P=p_\perp\mathsf I+(p_\parallel-p_\perp)\hat{\mathbf b}\hat{\mathbf b}$ is the anisotropic ion pressure tensor, closed by the polybaric pressure relations $p_\perp\propto N^\gamma B^\kappa$ and $p_\parallel=p_\perp(a_p+1)$, and $p_e$ is the isotropic electron pressure \cite{Bora2019}. Electron inertia has been neglected in the generalised Ohm's law, Eq.~(\ref{eq:ohm}).

Without the right-hand side of Eq.~(\ref{eq:ohm}) the system is ideal MHD, in which the fast magnetosonic wave is not dispersive: a large-amplitude compression keeps steepening until it forms a shock, and no solitary structure can exist. A soliton needs dispersion to balance this steepening, and the two terms on the right-hand side of Eq.~(\ref{eq:ohm}) supply it, both at ion scales. The Hall term $\mathbf J\times\mathbf B/eN$, which arises because the ions cannot follow the field on short scales, introduces dispersion at the ion inertial length $\lambda_i=V_A/\omega_{ci}$, the length to which the structure equations are normalised \cite{Stasiewicz2004,Bora2019}. The electron-pressure term carries the FLR effect. Its size relative to the convective electric field is
\begin{equation}
\frac{|\nabla p_e/(eN)|}{|\mathbf v\times\mathbf B|}\sim\frac{k_BT}{evBL}\sim\frac{m_iv_{th,i}}{eBL}=\frac{r_L}{L},
\label{eq:flr}
\end{equation}
so it becomes important when the scale $L$ of the structure approaches the ion Larmor radius $r_L$ \cite{Bora2019}. In the structure equations this term enters through $\beta_e$, and it is what turns the continuous family of periodic orbits of the Hall-MHD system into an aperiodic train of MS solitons with non-constant amplitudes \cite{Bora2019}. The width and amplitude of MS solitary structures are therefore set by $\lambda_i$, $r_L$ and the ion gyroperiod, and no electron scale appears in Eqs.~(\ref{eq:cont})--(\ref{eq:flr}).

Electron inertia, neglected in Eq.~(\ref{eq:ohm}), would matter only on scales close to the electron inertial length $\lambda_e=c/\omega_{pe}=\lambda_i(m_e/m_p)^{1/2}\approx\lambda_i/43$. (It becomes the dispersive scale only for propagation within $\approx(m_e/m_p)^{1/2}$\,rad of perpendicular to $\mathbf B_0$, a case that the single-spacecraft data here cannot identify.) In C1, $\lambda_i=65$--76\,km and hence $\lambda_e\approx1.5$--1.8\,km, whereas the pulses are 40--320\,$\lambda_i$, i.e.\ more than $10^3\,\lambda_e$, wide (Sect.~\ref{sec:plasma}). An electron-scale comparison, which in \cite{khusroo2026} served to show that the Cluster pulses were not electron-scale structures, therefore adds nothing for the WIND pulses, and it was not repeated. Electron moments were not used here.

\subsection{Data}\label{sec:data}

The magnetic field data were obtained from the WIND Magnetic Field Investigation (MFI) level-2 high-resolution product (WI\_H2\_MFI, version 04) \cite{lepping1995}, sampled every 0.092\,s in GSE coordinates. This product is used for every field quantity in the paper, including the r.m.s.\ field over each SWE spectrum on 19--21 January. The interval analysed below contains no fill values. Seven gaps longer than 1.5 samples (0.61\% of the interval, the longest 0.28\,s) were bridged by linear interpolation. The magnetometer switched range six times, and at each switch $\Bmag$ simply continues the trend of the neighbouring samples, with no step offset (Appendix~\ref{app:pipeline}, steps 1--3).

Plasma parameters were obtained from the WIND Solar Wind Experiment (SWE) Faraday-cup H1 product (WI\_H1\_SWE, version 01) \cite{ogilvie1995,kasper2006}, which provides one spectrum every 92\,s. Bi-Maxwellian non-linear fits give the density, the velocity and the perpendicular and parallel thermal speeds, each with a 1$\sigma$ uncertainty; moments and a fit-quality flag are provided as well. For each spectrum, $B$ is taken as the r.m.s.\ MFI field over the same 92-s accumulation, so that the thermal and magnetic pressures refer to the same plasma.

Two screening rules were applied to the SWE data. A spectrum was rejected only when its fit flag marked the fit as unreliable (0--2) \emph{and} its fitted density or speed disagreed with the moment analysis of the same spectrum (a density ratio outside 1/3--3, or a speed difference above 400\,km\,s$^{-1}$). This removed just one spectrum, at 19:30:50\UT, where the fit gave 87.8\,cm$^{-3}$ and 1669\,km\,s$^{-1}$ against moments of 19.9\,cm$^{-3}$ and 956\,km\,s$^{-1}$. Thermal speeds below 5\,km\,s$^{-1}$ or uncertain by more than 50\% were also discarded, as were anisotropies whose $T_\parallel/T_\perp$ was uncertain by more than 100\% or whose $T_\perp/T_\parallel$ fell outside 0.1--10 \cite{hellinger2006} (Appendix~\ref{app:pipeline}, step 4). Hourly Dst values are from the WDC for Geomagnetism, Kyoto \cite{nose2015}, and 3-h Kp values from GFZ Potsdam \cite{matzka2021}.

\subsection{Choice of the analysis window}\label{sec:window}

The framework was applied to the one sheath window in which magnetic pressure dominates ($\beta<1$) shown in Fig. \ref{fig:icme}. In such a plasma the mirror instability, which requires $\beta_\perp(T_\perp/T_\parallel-1)>1$, i.e.\ $T_\perp/T_\parallel>1+1/\beta_\perp>2$, needs a strong perpendicular anisotropy, so compressive structures there are unlikely to be mirror modes, the most common alternative interpretation of compressive sheath structures \cite{tsurutani2011}. MS soliton theory has been verified against Cluster observations for $0.1<\beta<10$ \cite{Stasiewicz2004} and applied to the high-$\beta$ magnetopause ($\beta\approx20$) \cite{Bora2019}, so C1 lies within the range where the theory has been tested. Windows with $\beta>1$ serve as controls (Sect.~\ref{sec:controls_method}).

\subsection{Controls and null test}\label{sec:controls_method}

A validation has to show that the framework can reject, not just that it can accept. The full pipeline was therefore run, with identical thresholds, on five 250-s control windows: the three high-$\beta$ sheath windows C2--C4, the upstream solar wind (18:30:00--18:34:10\UT) and the magnetic ejecta (23:10:00--23:14:10\UT). In each window the wavelet background is the time-mean power over the 26\,min 40\,s following the window start, the same rule as for the analysis window, and pulse-by-pulse MVA was applied to every pulse detected (Appendix~\ref{app:pipeline}, step 16).

A pulse can stand out in the wavelet power for two quite different reasons: it may be a genuine coherent structure, or simply a chance peak of turbulence. Because turbulent fluctuations are intermittent, such chance peaks are common, and the $\chi^2$ significance test of Sect.~\ref{sec:cwt}, which assumes Gaussian noise, cannot tell the two apart. Surrogate data provide the necessary comparison. A surrogate keeps the power spectrum and the amplitude distribution of the data but randomises the Fourier phases, and in doing so destroys any coherent structure \cite{theiler1992}. Whatever the data show that the surrogates cannot reproduce must therefore come from phase coherence, which is the defining property of a solitary structure.

For this null test, 200 iterative amplitude-adjusted Fourier-transform (IAAFT) surrogates \cite{schreiber1996,theiler1992} of $\Bmag$ in the analysis window were generated. Each has the same power spectrum and amplitude distribution as the data, but random phases, so it contains no coherent structures. The number of surrogates sets the smallest attainable $p$-value, $p=1/(N_s+1)$ when no surrogate is as extreme as the data (Eq.~\ref{eq:pvalue}); $N_s=200$ therefore allows significance down to $p\approx0.005$, well below the conventional 0.05 level, which is required when several pulses are tested together, and it gives stable estimates of the 95th percentiles of the surrogate distributions \cite{theiler1992,davison1997}. Each surrogate was refined with 100 iterations of the IAAFT algorithm, well beyond the few tens needed for its spectrum and amplitude distribution to converge \cite{schreiber1996}. Stage 1 and the wavelet test were then applied to every surrogate, using the observed background (Appendix~\ref{app:pipeline}, steps 17--18; the IAAFT algorithm and the $p$-values are given in Appendix~\ref{app:iaaft}). In simple terms, the test asks whether the pulses could be chance bumps of turbulence. Each surrogate is a scrambled copy of the C1 record: it contains the same field values and the same mix of fluctuation scales as the data, but the timing relations between these scales are random, so the fluctuations can no longer line up to build a coherent pulse \cite{theiler1992,schreiber1996}. Any pulse found in a surrogate is therefore produced by chance. The pulse-detection procedure was applied to each surrogate exactly as to the observed data. If the observed pulses exceed those in nearly all surrogates, random fluctuations are an unlikely explanation.

%% 
%% ===========================================================================
\section{The event}\label{sec:event}
%% ===========================================================================

The storm of 19--20 January 2026 (NOAA G4 \cite{noaascales,matzka2021}) was driven by a full-halo CME, first seen by SOHO/LASCO C2 \cite{domingo1995,brueckner1995} at 18:12\UT\ on 18 January 2026 and associated with an X1.9 flare from NOAA Active Region 14341 (S15E20) \cite{donki}. At the time, WIND was at $(234,-91,7)\,R_E$ (GSE; Sect.~\ref{sec:data}).

\begin{figure}[!t]
\centering
\includegraphics[width=\textwidth]{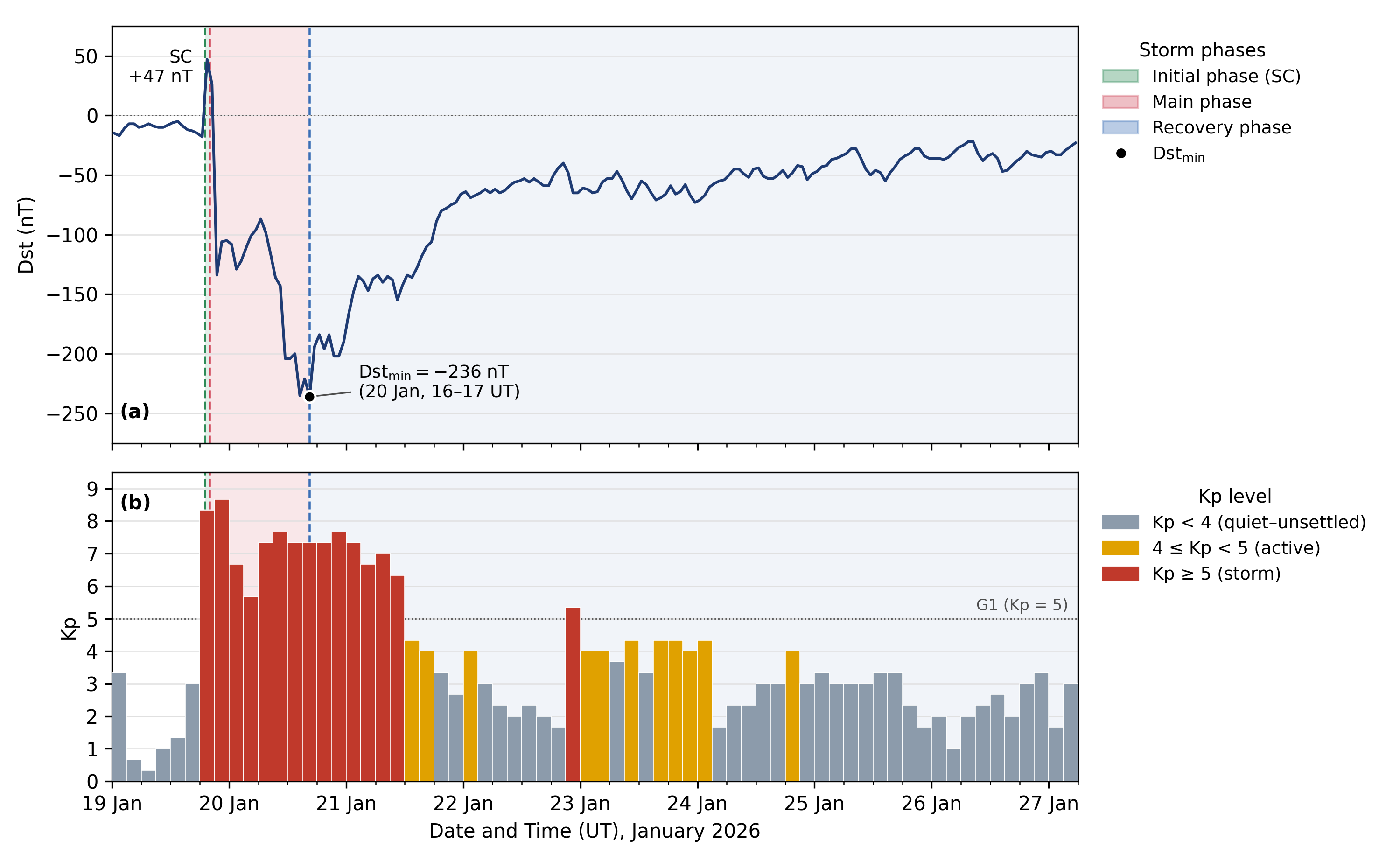}
\caption{Geomagnetic conditions from 19 January 00:00\,UT to 27 January 06:00\,UT 2026: (a) Dst and (b) Kp. Dashed lines and shading mark the initial (green), main (red) and recovery (blue) phases; the black dot marks Dst$_{\min}=-236$\,nT.}
\label{fig:dstkp}
\end{figure}

In the provisional Dst index (Fig.~\ref{fig:dstkp}) the storm sudden commencement (SC) appears in the 19--20\UT\ hour on 19 January, when Dst rises to $+47$\,nT. A two-step main phase follows: Dst drops to $-134$\,nT in the 21--22\UT\ hour on 19 January and then to Dst$_{\min}=-236$\,nT in the 16--17\UT\ hour on 20 January. Kp reaches $8^+$ in 18--21\UT\ and peaks at $9^-$ in 21--24\UT\ on 19 January.

\begin{figure}[!t]
\centering
\includegraphics[width=\textwidth]{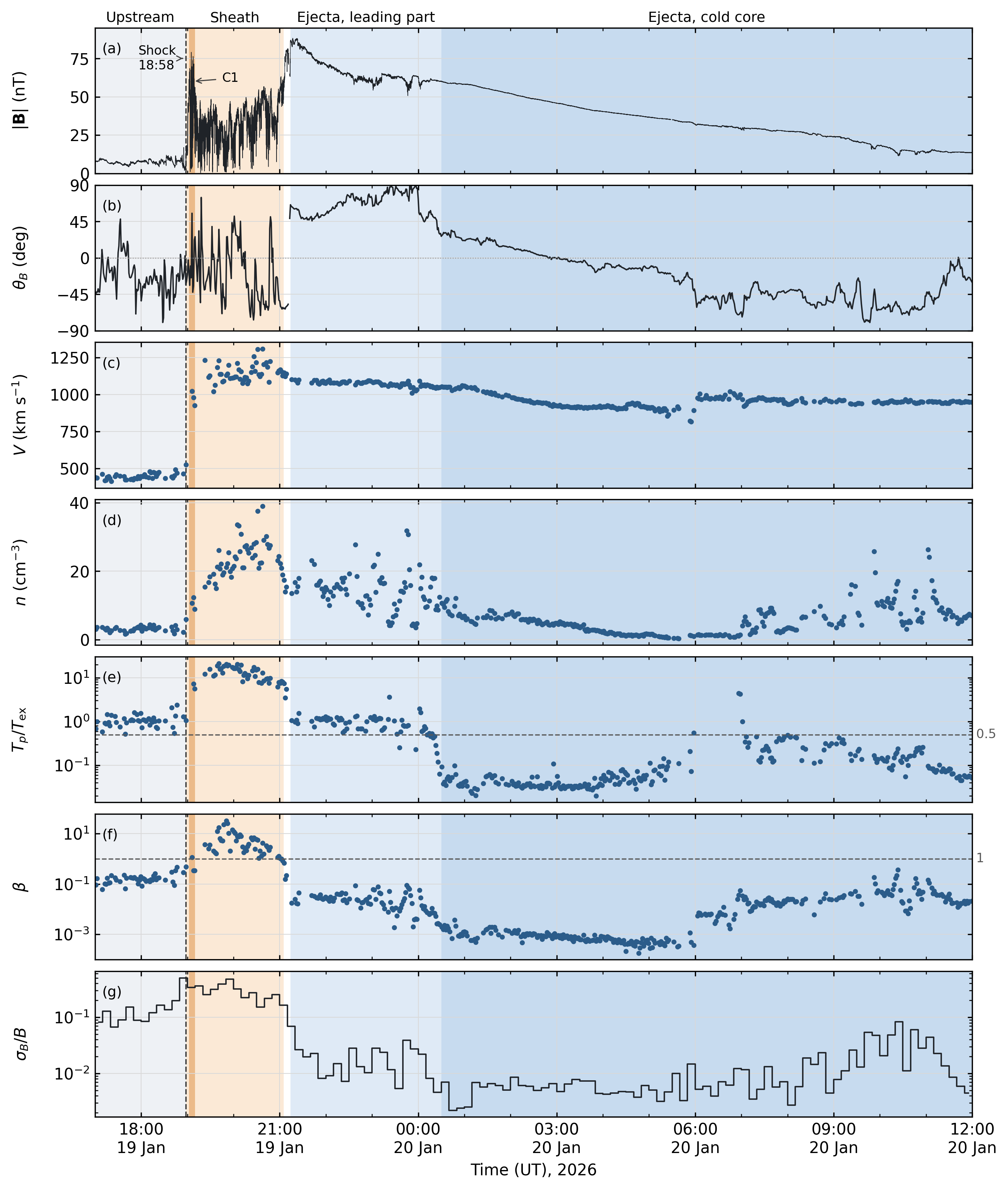}
\caption{The ICME at WIND, 19 January 17:00\UT\ to 20 January 12:00\UT\ 2026. (a) $\Bmag$ at the full 10.87-Hz resolution of the MFI H2 product; (b) field latitude $\theta_B$ (GSE, 1-min averages); (c) proton speed and (d) density from the screened SWE spectra; (e) $T_p/T_{\rm ex}$, with the ejecta threshold 0.5 \cite{richardsoncane1995} dashed; (f) $\beta=2\mu_0nk_BT_\perp/B_{\rm rms}^2$, with $\beta=1$ dashed; (g) $\sigma_B/B$ over 10-min intervals. Shading marks the upstream wind, the sheath and the two parts of the magnetic ejecta (Table~\ref{tab:regions}), with the 21:05--21:14\UT\ transition left unshaded; the dashed vertical line marks the shock (18:58:10\UT) and the orange band window C1.}
\label{fig:icme}
\end{figure}

WIND observed the ICME from the arrival of its shock at 18:58:10\UT\ on 19 January until about midday on 20 January (Fig.~\ref{fig:icme}). Its three regions are separated with standard criteria: the proton temperature $T_p$ relative to the temperature $T_{\rm ex}$ expected for normal solar wind of the same speed, for which $T_p/T_{\rm ex}<0.5$ marks ejecta material \cite{richardsoncane1995}; the plasma $\beta$; and the variability of the field, measured as the standard deviation of $\Bmag$ divided by its mean over 10-min intervals, $\sigma_B/B$. Figure~\ref{fig:icme} shows these quantities over the whole event, and Table~\ref{tab:regions} lists their values in each region. Upstream of the shock the wind is slow and quiet, with $T_p/T_{\rm ex}\approx1.0$ and $\beta\approx0.16$. Between the shock and 21:05\UT\ the plasma has the properties of a sheath: it is more than twice as fast and about seven times as dense as the upstream wind, about thirteen times hotter than expected for its speed, high-$\beta$ and highly variable. The magnetic ejecta begins at $\approx$21:14\UT, when $\Bmag$ rises to $\approx$85\,nT, $\beta$ falls below 0.1 and $\sigma_B/B$ drops to $\approx$0.007, forty times lower than in the sheath. Over the following $\approx$11\,h the field direction rotates smoothly, its latitude changing from $+84^\circ$ to $-65^\circ$ (GSE) while $\Bmag$ declines from $\approx$87 to 14\,nT. The leading $\approx$3\,h of the ejecta has a near-normal temperature (median $T_p/T_{\rm ex}\approx0.97$), but from $\approx$00:30\UT\ on 20 January 85\% of the spectra have $T_p/T_{\rm ex}<0.5$ (median 0.09 over the ejecta); the smooth rotation, low $\beta$ and low temperature are the signatures of a flux-rope ejecta \cite{kilpua2017,richardsoncane1995}. Window C1 (19:02--19:10\UT) therefore lies in the sheath, 4--12\,min behind the shock and about 2\,h ahead of the ejecta. Its plasma is shocked solar wind ($T_p/T_{\rm ex}=5.6$--7.3, $\sigma_B/B\approx0.36$), not ejecta material.

\begin{table}[!t]
\caption{Plasma and field properties of the ICME regions observed by WIND on 19--20 January 2026. $N_{\rm sp}$: number of screened SWE spectra; $V$, $n$, $T_p/T_{\rm ex}$ and $\beta=2\mu_0nk_BT_\perp/B_{\rm rms}^2$: medians over the spectra of each region (ranges over the C1 spectra, as in Table~\ref{tab:plasma}); $\Bmag$: median of the MFI H2 field; $\sigma_B/B$: median over 10-min intervals; $f_{0.5}$: fraction of spectra with $T_p/T_{\rm ex}<0.5$, the ejecta criterion of \cite{richardsoncane1995}. The ejecta medians are taken up to 12:00\UT\ on 20 January, after the field rotation has ended.}
\label{tab:regions}
\centering
\footnotesize
\setlength{\tabcolsep}{2.5pt}
\begin{tabular}{@{}llcccccccc@{}}
\toprule
Region & Interval (UT) & $N_{\rm sp}$ & $V$ (km\,s$^{-1}$) & $n$ (cm$^{-3}$) & $\Bmag$ (nT) & $T_p/T_{\rm ex}$ & $\beta$ & $\sigma_B/B$ & $f_{0.5}$ \\
\midrule
Upstream wind       & 19 Jan 17:00--18:55& 43  & 445  & 3.2  & 7.5  & 1.0  & 0.16  & 0.12  & 0\%  \\
Sheath              & 19 Jan 18:58--21:05& 54  & 1140 & 22.5 & 34   & 13   & 3.3   & 0.27  & 0\%  \\
\quad C1            & 19 Jan 19:02--19:10& 3   & 927--1023 & 8.9--12.4 & 51 & 5.6--7.3 & 0.37--0.75 & 0.36 & 0\% \\
Magnetic ejecta     & 19 Jan 21:14--20 Jan 12:00& 391 & 960  & 5.9  & 38   & 0.09 & 0.008 & 0.007 & 68\% \\
\quad leading part  & 19 Jan 21:14--20 Jan 00:30& 89  & 1080 & 14.3 & 63   & 0.97 & 0.02  & 0.014 & 11\% \\
\quad cold core     & 20 Jan 00:30--12:00& 302 & 950  & 4.7  & 31   & 0.06 & 0.002 & 0.007 & 85\% \\
\botrule
\end{tabular}
\end{table}

\begin{figure}[!t]
\centering
\includegraphics[width=\textwidth]{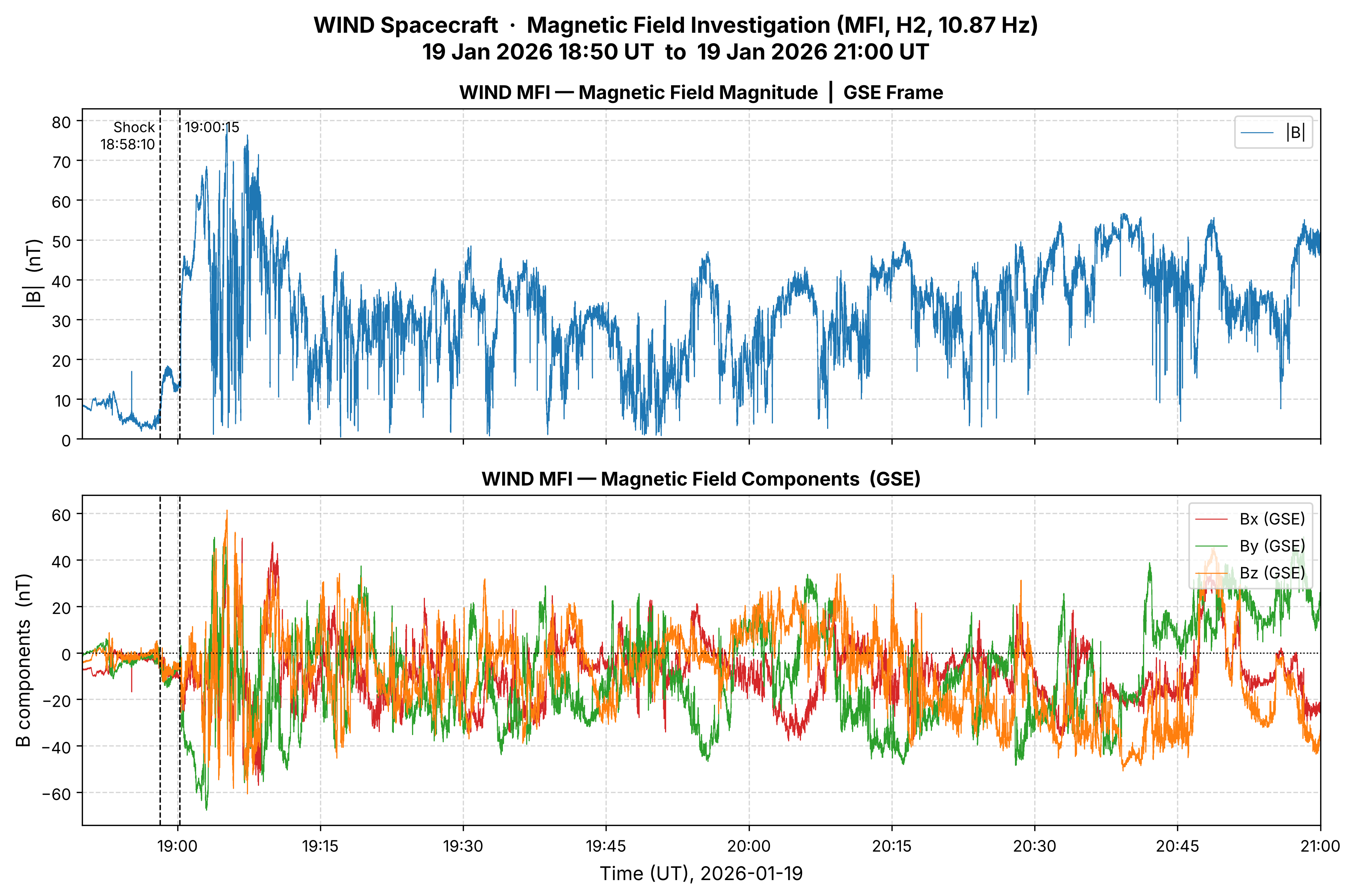}
\caption{WIND/MFI field magnitude (top) and GSE components (bottom), 19 January 2026, 18:50--21:00\UT, from the H2 product at its full 10.87-Hz resolution (no averaging). Dashed lines mark the shock (18:58:10\UT) and the second discontinuity (19:00:15\UT). Gaps longer than 1\,s are left blank.}
\label{fig:mfi}
\end{figure}

Inside the sheath (Fig.~\ref{fig:mfi}) the field varies strongly, with the largest fluctuations, between $\approx$1 and 79\,nT, in the first $\approx$10\,min. At WIND the transition into the sheath happens in two steps. $\Bmag$ first rises from $\approx$4 to $\approx$16\,nT at 18:58:10\UT, at the shock, and then from $\approx$13 to $\approx$42\,nT at 19:00:15\UT. An overall compression of $\Bmag$ by a factor of $\sim$11 exceeds the maximum of 4 possible at a single fast shock \cite{baumjohann1996}, so the second jump must be a separate discontinuity inside the sheath. The plasma behind it is shocked solar wind rather than ejecta material (Table~\ref{tab:regions}), so this jump is not the leading edge of the ejecta either. The shock normal was estimated from magnetic coplanarity and from MVA across the ramp \cite{schwartz1998} (Appendix~\ref{app:pipeline}, step 19, and Appendix~\ref{app:shock}). With upstream and downstream averages taken outside the $\approx$30-s ramp, coplanarity gives $\theta_{Bn}=65^\circ$ (median of 36 combinations of averaging windows; interquartile range 52--$71^\circ$, full range 36--$75^\circ$), and MVA across the ramp gives $70^\circ$ with an intermediate-to-minimum eigenvalue ratio of only 3.3, so the shock is oblique to quasi-perpendicular rather than quasi-parallel. The geometry of the second jump cannot be determined: the two methods disagree by $73^\circ$. Since no SWE spectrum covers 18:58--19:06\UT, the Mach numbers could not be determined either.

\begin{figure}[!t]
\centering
\includegraphics[width=\textwidth]{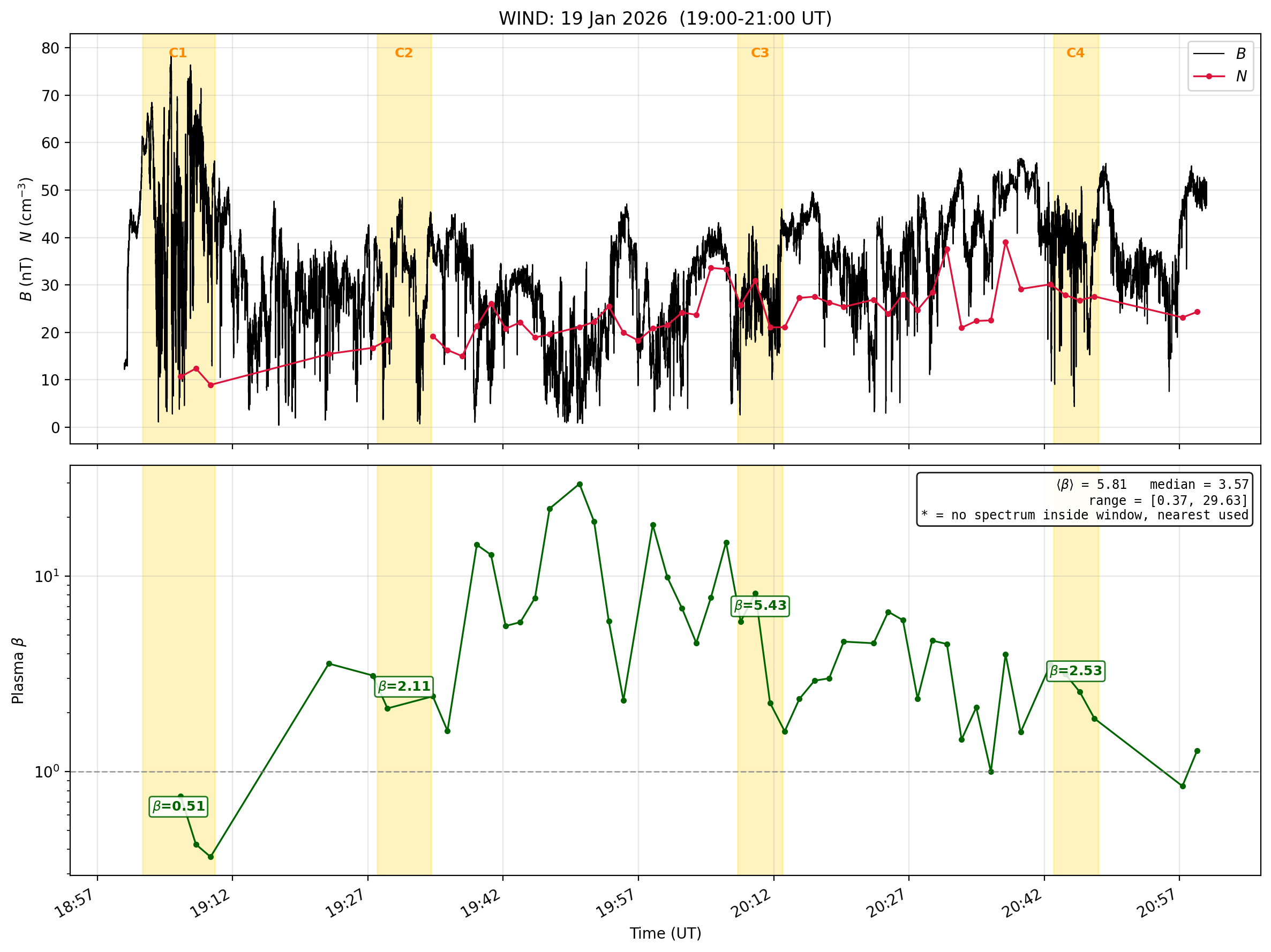}
\caption{Top: $\Bmag$ (black, MFI) and proton density $N$ (red, SWE), 19:00--21:00\UT, with windows C1--C4 shaded. Bottom: $\beta=2\mu_0nk_BT_\perp/B^2$ (log scale), with $B$ the r.m.s.\ field over each 92-s spectrum, labelled with the window mean; the dashed line marks $\beta=1$.}
\label{fig:windows}
\end{figure}

Four candidate windows were defined around the largest isolated $\Bmag$ enhancements (Fig.~\ref{fig:windows}): C1 19:02--19:10, C2 19:28--19:34, C3 20:08--20:13 and C4 20:43--20:48\UT. Their mean $\beta$ values are 0.51, 2.11, 5.43 and 2.53, so only C1, immediately behind the shock, has $\beta<1$. This is the window to which the framework is applied in Sect.~\ref{sec:application}; the others serve as controls.

%% ===========================================================================
\section{Application of the framework}\label{sec:application}
%% ===========================================================================

The field analyses below use 19:03:20--19:07:30\UT, the part of C1 that contains the compressive pulses, and the plasma parameters come from the three SWE spectra in C1.

\subsection{Stage 1: candidate selection}\label{sec:stage1}

Between 19:03:20 and 19:07:30\UT, 272 local maxima of $\Bmag$ have a prominence of at least 1\,nT. Of these, 29 have FWHM $\ge1.5$\,s, and after merging maxima that belong to the same structure 26 candidates remain (Appendix~\ref{app:pipeline}, steps 6--8; prominence and width are defined in Appendix~\ref{app:stage1}). Candidate counts on their own say little about coherent structure, because surrogates with the same spectrum give just as many (Sect.~\ref{sec:controls}). As a robustness check, the original Cluster thresholds (Eq.~\ref{eq:stage1}) were also applied unchanged. They keep 22 of 74 maxima, and all seven pulses identified in Sect.~\ref{sec:cwt} are among them, each within 0.1\,s. The identification therefore does not depend on how Stage 1 was adapted.

\subsection{Stage 2: multi-diagnostic analysis}\label{sec:stage2}

\subsubsection{D1: morphology and localised wavelet power}\label{sec:cwt}

To isolate the dominant structures, $\Bmag$ was transformed with the Mexican-hat wavelet \cite{Torrence1998}
\begin{equation}
W(s,t)=\frac{1}{\sqrt{s}}\int\Bmag(t')\,\psi\!\left(\frac{t'-t}{s}\right)\mathrm{d}t',\qquad
\psi(\tau)=\frac{2}{\sqrt3\,\pi^{1/4}}(1-\tau^2)e^{-\tau^2/2},
\label{eq:cwt}
\end{equation}
whose single lobe matches the shape of an isolated pulse. The power was rectified by scale ($|W|^2/s$) \cite{liu2007} and kept only where $W>0$. After merging adjacent maxima that belong to one structure, a pulse was accepted when its local power, at periods of 1--4 times its FWHM within its half-maximum interval, exceeded both 25\% of the strongest pulse power and 3.84 times the time-averaged power of the sheath (19:03:20--19:30:00\UT), which is the 95\% level of $\chi^2_1$ \cite{Torrence1998} (Appendix~\ref{app:pipeline}, steps 9--10, and Appendix~\ref{app:d1}).

\begin{figure}[!t]
\centering
\includegraphics[width=0.85\textwidth]{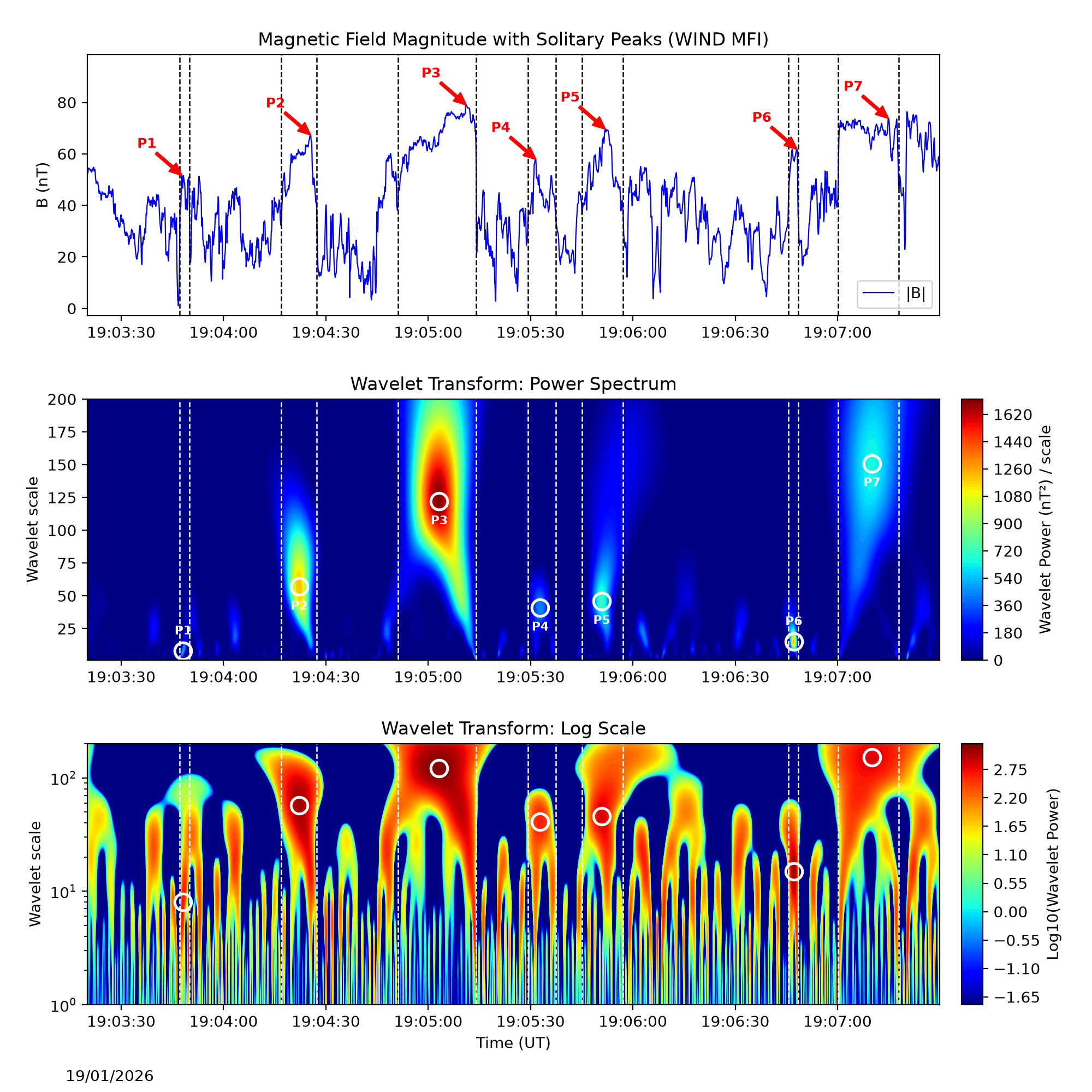}
\caption{Window C1, 19:03:20--19:07:30\UT. Top: $\Bmag$ with pulses P1--P7 (arrows); dashed lines bracket each pulse's half-maximum interval. Middle: Mexican-hat wavelet power $|W|^2/s$ ($W>0$). Bottom: $\log_{10}$ wavelet power on a logarithmic scale axis. Circles mark each pulse's power maximum.}
\label{fig:wavelet}
\end{figure}

Seven of the 26 candidates, P1--P7, pass this test (Fig.~\ref{fig:wavelet}, Table~\ref{tab:pulses}). Their FWHMs of 2.8--23\,s correspond to 1.9--15.6 proton gyroperiods for the window-mean field ($T_{ci}=1.47$\,s), well within the range $1\le\Delta t/T_{ci}\le30$ of the framework. Their peak fields are 52--79\,nT, their prominences 41--76\,nT, and each carries an isolated column of wavelet power 9--41 times the sheath background. The pulses are separated by 20 to 56\,s, so they form an aperiodic train. It is worth noting that 23 of the 26 candidates exceed the 95\% level; the 25\% criterion simply selects the seven brightest. Each pulse was therefore also tested against the surrogates (Sect.~\ref{sec:controls}). P1, P2, P3 and P6 exceed the 95th percentile of the pulses accepted in the surrogates (19.9 times the background; at most 2.2\% of the surrogate pulses are as strong as any of them), whereas P4, P5 and P7 (8.7--15.5) do not. Allowing for the seven tests with the maximum statistic \cite{westfall1993}, only P6 is stronger than the strongest pulse of every surrogate ($p=0.005$); P1--P3 are matched by the strongest surrogate pulse in 13--22\% of the surrogates, so their individual significance holds per pulse but not after this correction (Appendix~\ref{app:pipeline}, step 18).

\begin{table}[!t]
\caption{Pulses P1--P7 in window C1. Prominence is measured relative to the deeper adjacent minimum and normalised to the window-mean $\langle\Bmag\rangle=41.9$\,nT. $\Delta t/T_{ci}$ uses $T_{ci}=1.47$\,s ($\langle\Bmag\rangle=44.5$\,nT over 19:03--19:08\UT). $P_{\rm max}$ is the period of maximum wavelet power and $P/P_{\rm bg}$ the local power relative to the sheath background (95\% level: 3.84). $L=V_{sw}\,$FWHM with $V_{sw}=980$\,km\,s$^{-1}$; $\lambda_i=70$\,km.}
\label{tab:pulses}
\centering
\footnotesize
\setlength{\tabcolsep}{3pt}
\begin{tabular}{@{}lccccccccc@{}}
\toprule
Pulse & Peak (UT) & $\Bmag_{\rm pk}$ (nT) & Prom.\ (nT) & Prom./$\langle\Bmag\rangle$ & FWHM (s) & $\Delta t/T_{ci}$ & $P_{\rm max}$ (s) & $P/P_{\rm bg}$ & $L$ ($10^3$\,km) / $L/\lambda_i$ \\
\midrule
P1 & 19:03:47.7 & 51.7 & 41.2 & 0.98 & 2.9  & 2.0  & 2.9  & 24.8 & 2.8 / 40 \\
P2 & 19:04:25.4 & 67.4 & 64.1 & 1.53 & 10.4 & 7.1  & 21.0 & 23.7 & 10.2 / 146 \\
P3 & 19:05:11.1 & 79.1 & 76.3 & 1.82 & 23.0 & 15.6 & 44.9 & 22.9 & 22.5 / 322 \\
P4 & 19:05:31.5 & 57.9 & 44.3 & 1.06 & 8.1  & 5.5  & 15.1 & 10.0 & 7.9 / 113 \\
P5 & 19:05:51.8 & 69.7 & 65.9 & 1.57 & 12.1 & 8.2  & 16.9 & 15.5 & 11.9 / 169 \\
P6 & 19:06:48.0 & 61.8 & 45.3 & 1.08 & 2.8  & 1.9  & 5.5  & 41.2 & 2.7 / 39 \\
P7 & 19:07:14.8 & 73.9 & 51.0 & 1.22 & 17.8 & 12.1 & 55.6 & 8.7  & 17.4 / 249 \\
\botrule
\end{tabular}
\end{table}

\subsubsection{D2: compressibility and polarisation}\label{sec:mva}

\begin{figure}[!t]
\centering
\includegraphics[width=0.9\textwidth]{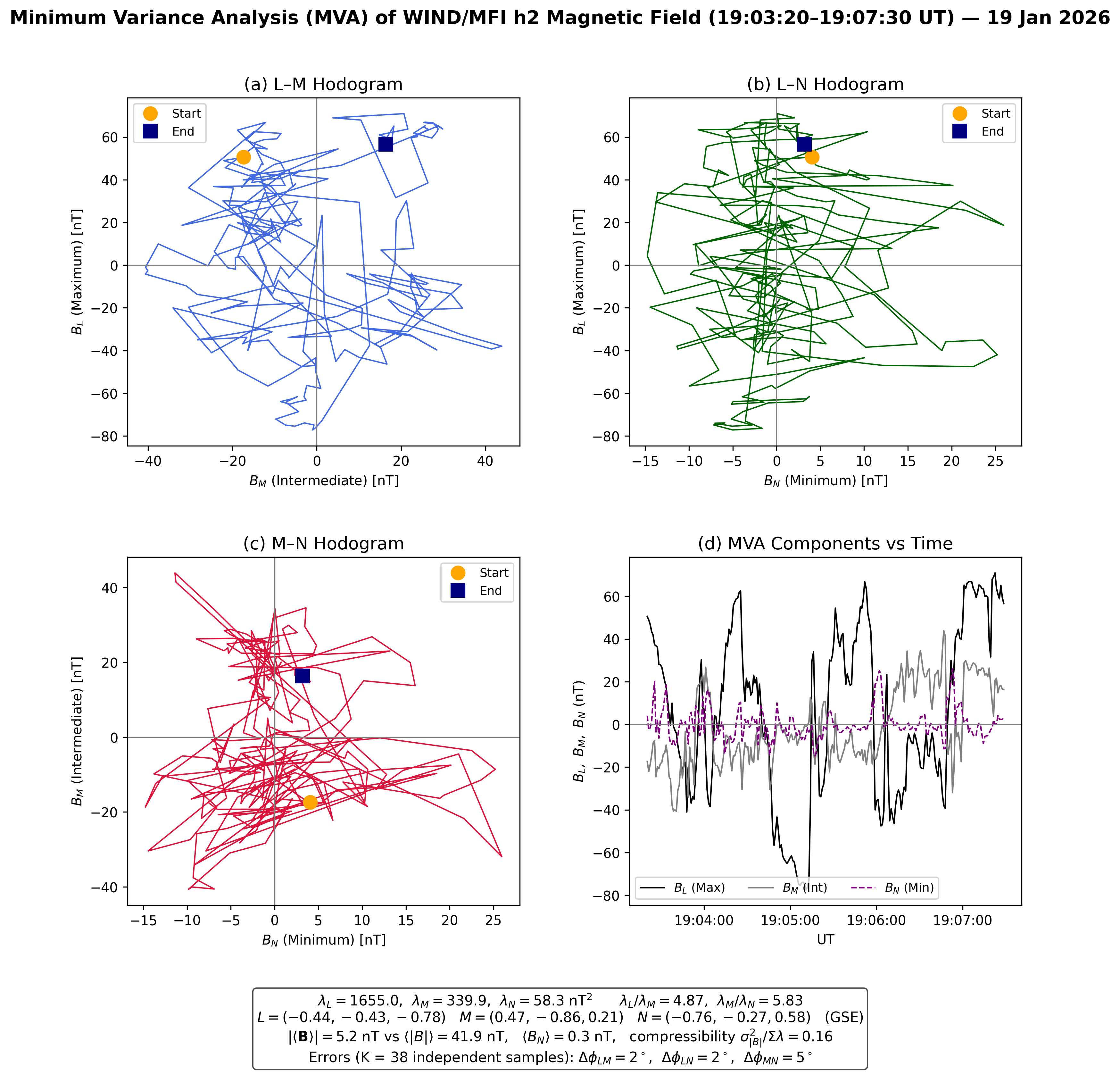}
\caption{MVA of the WIND/MFI field over 19:03:20--19:07:30\UT. (a) $L$--$M$, (b) $L$--$N$ and (c) $M$--$N$ hodograms (circle: start; square: end; 1-s averages for display). (d) $B_L$, $B_M$, $B_N$ versus time, with eigenvalues, eigenvectors (GSE) and angular errors.}
\label{fig:mva}
\end{figure}

MVA \cite{sonnerup1998} of the interval 19:03:20--19:07:30\UT\ (2704 samples; Fig.~\ref{fig:mva}) gives eigenvalue ratios $\lambda_L/\lambda_M=4.87$ and $\lambda_M/\lambda_N=5.83$. $B_L$ reverses sign several times, swinging between $\approx-80$ and $+75$\,nT. As a result $|\langle\mathbf B\rangle|=5.2$\,nT is small compared with $\langle\Bmag\rangle=41.9$\,nT, and only 16\% of the variance is in $\Bmag$. The hodograms are bounded and non-elliptical, with no coherent rotation. The MVA equations, including the angular errors, are given in Appendix~\ref{app:d2}.

Because these reversals dominate the variance of the whole interval, MVA was also applied to each pulse separately (Table~\ref{tab:mvapulses}). A pulse was classed as compressive when its maximum-variance direction lies within $30^\circ$ of the local mean field and $B_L$ follows $\Bmag$ ($r\ge0.8$; Appendix~\ref{app:pipeline}, step 11). P2, P3, P4 and P6 meet both conditions ($10$--$23^\circ$, $r=0.88$--0.98), so they compress the field along $\mathbf B_0$. P1, P5 and P7 are mixed, combining compression with some rotation.

\begin{table}[!t]
\caption{Pulse-by-pulse MVA. $\theta_{LB_0}$: angle between the maximum-variance direction and the local mean field; $r$: correlation of $B_L$ with $\Bmag$; $\delta B/B_0$: peak-to-peak $\Bmag$ change relative to $|\mathbf B_0|$.}
\label{tab:mvapulses}
\centering
\begin{tabular}{@{}lccccc@{}}
\toprule
Pulse & $\lambda_L/\lambda_M$ & $\theta_{LB_0}$ & $r(B_L,\Bmag)$ & $\delta B/B_0$ & Class \\
\midrule
P1 & 1.4  & $35^\circ\pm13^\circ$ & 0.78 & 1.53 & mixed \\
P2 & 5.9  & $23^\circ\pm9^\circ$  & 0.98 & 1.39 & compressive \\
P3 & 9.5  & $10^\circ\pm4^\circ$  & 0.88 & 1.80 & compressive \\
P4 & 4.2  & $14^\circ\pm6^\circ$  & 0.94 & 1.56 & compressive \\
P5 & 39.7 & $32^\circ\pm2^\circ$  & 0.32 & 2.07 & mixed \\
P6 & 33.8 & $22^\circ\pm1^\circ$  & 0.89 & 1.36 & compressive \\
P7 & 7.1  & $41^\circ\pm4^\circ$  & 0.83 & 0.94 & mixed \\
\botrule
\end{tabular}
\end{table}

\subsubsection{D3: spectral properties}\label{sec:psd}

\begin{figure}[!t]
\centering
\includegraphics[width=\textwidth]{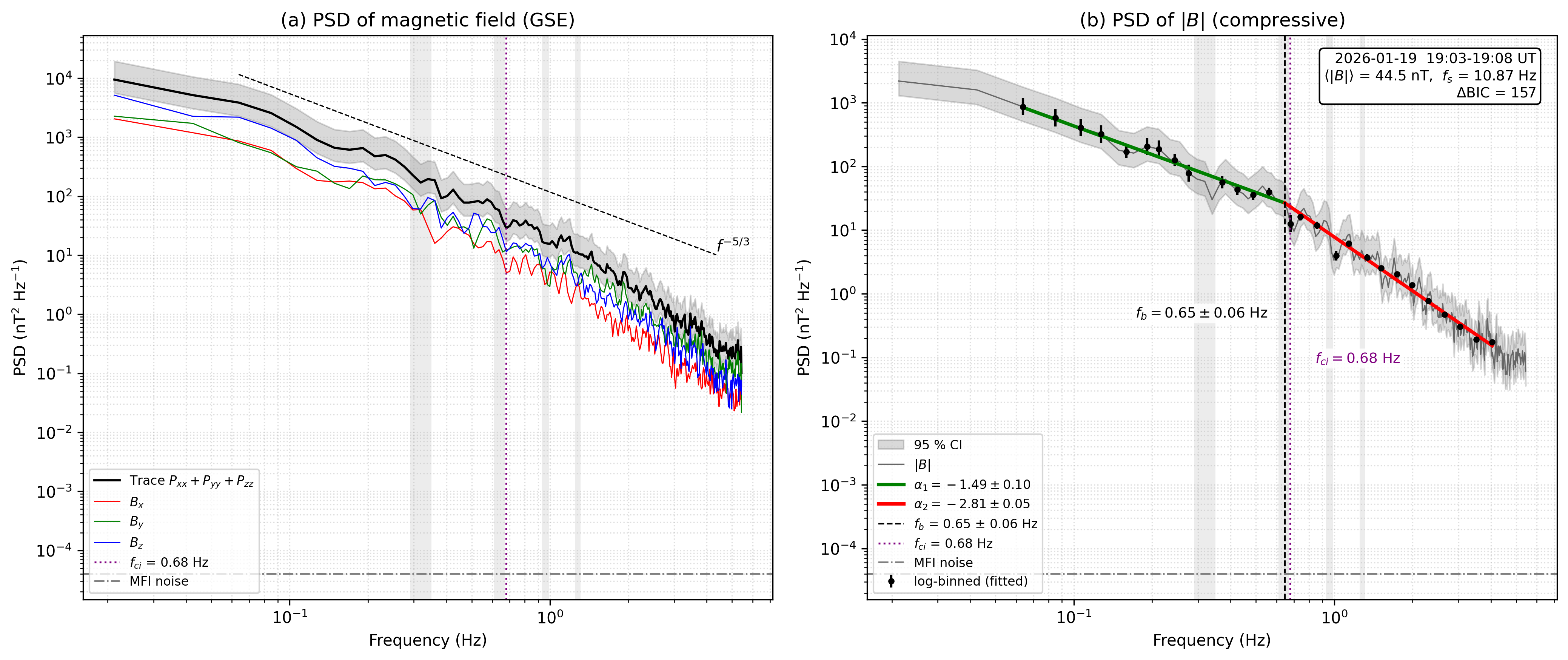}
\caption{PSD, 19:03--19:08\UT\ ($\langle\Bmag\rangle=44.5$\,nT, $f_s=10.87$\,Hz). (a) Component and trace PSD (GSE) with 95\% confidence band for the trace and an $f^{-5/3}$ reference; the dotted line marks $f_{ci}$. (b) PSD of $\Bmag$ with 95\% confidence band, log-binned values used in the fit (points) and the broken-power-law fit; dashed and dotted lines mark $f_b$ and $f_{ci}$. Grey bands: masked spin harmonics. Dash-dotted line: MFI noise level.}
\label{fig:psd}
\end{figure}

PSDs for 19:03--19:08\UT\ (Fig.~\ref{fig:psd}) were estimated with Welch's method \cite{Welch1967}, using 512-sample segments, a Hann window and 50\% overlap, which gives $\approx$21 degrees of freedom \cite{percival1993}. The spin tone (0.32\,Hz) and three of its harmonics were masked (Appendix~\ref{app:pipeline}, step 12; the estimator, the fits and the BIC are given in Appendix~\ref{app:d3}). The compressive ($\Bmag$) spectrum is broadband, with no narrowband peak, and a broken power law fits it far better than a single power law ($\Delta\mathrm{BIC}=157$, where values above 10 already count as very strong evidence) \cite{schwarz1978,kassraftery1995}. The fit gives $\alpha_1=-1.49\pm0.10$, $\alpha_2=-2.81\pm0.05$ and $f_b=0.65\pm0.06$\,Hz. The break lies close to the proton cyclotron frequency $f_{ci}=0.68$\,Hz ($k\lambda_i\approx0.29$, $kr_L\approx0.21$) and is present in both halves of the interval. The compressibility $P_{\Bmag}/(P_{xx}+P_{yy}+P_{zz})$ is 0.35. Since $f_b$ is close to the masked second spin harmonic, the fit was repeated with 0.55--0.75\,Hz or 0.5--0.8\,Hz excluded and with segment lengths of 256 and 1024 samples. The break stays strongly supported in every case ($\Delta\mathrm{BIC}=105$--157), with $\alpha_2=-2.80$ to $-2.87$ and $f_b=0.65$--0.81\,Hz, i.e.\ 0.95--1.2\,$f_{ci}$. It is therefore robust, and it lies at ion scales, close to but not exactly at $f_{ci}$.

\subsubsection{D4: plasma parameters and scales}\label{sec:plasma}

\begin{figure}[!t]
\centering
\includegraphics[width=\textwidth]{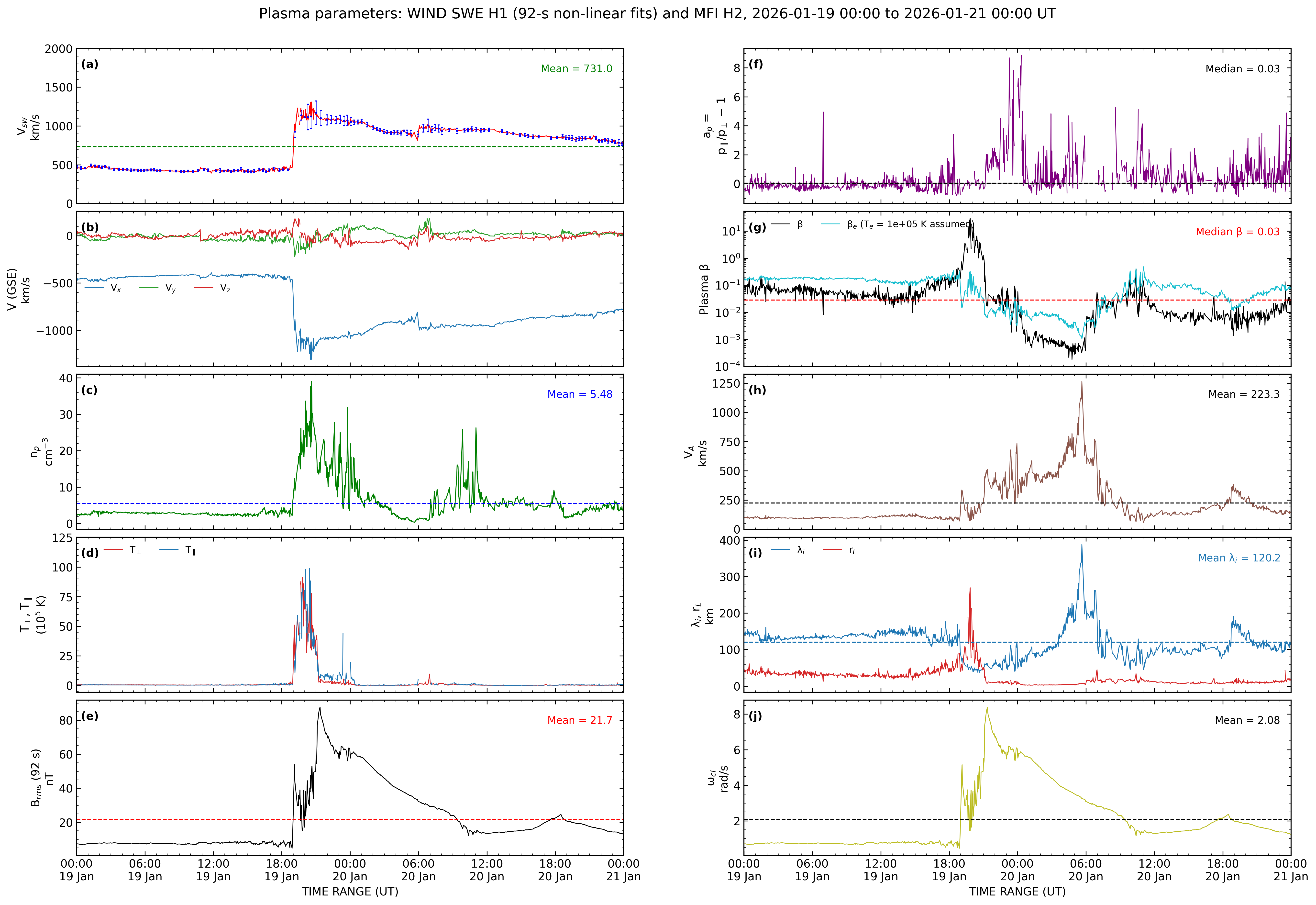}
\caption{Plasma parameters, 19 January 00:00\UT\ to 21 January 00:00\UT, from the screened WIND/SWE 92-s non-linear fits (Sect.~\ref{sec:data}) and the WIND/MFI H2 field (r.m.s.\ over each spectrum). Left, measured: (a) proton bulk speed with 1$\sigma$ uncertainties (every tenth spectrum); (b) GSE velocity components; (c) proton density; (d) $T_\perp$ and $T_\parallel$; (e) $B_{\rm rms}$. Right, derived: (f) anisotropy $a_p$; (g) $\beta$ and $\beta_e$ ($T_e=10^5$\,K assumed); (h) $V_A$; (i) $\lambda_i$ and $r_L$; (j) $\omega_{ci}$. Dashed horizontal lines mark the mean or median of each quantity.}
\label{fig:swe2d}
\end{figure}

\begin{figure}[!t]
\centering
\includegraphics[width=\textwidth]{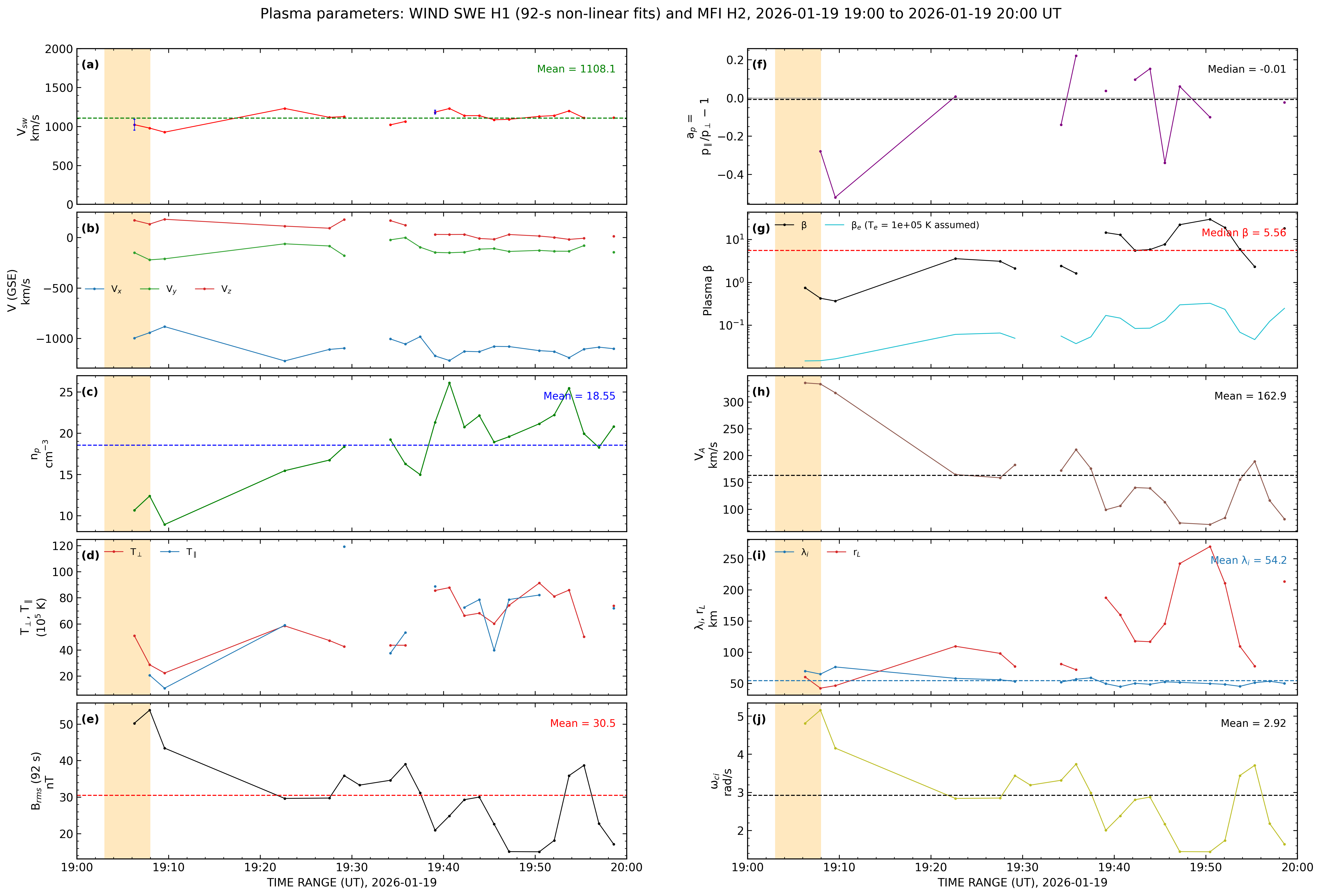}
\caption{As Fig.~\ref{fig:swe2d}, panels (a)--(j), for 19:00--20:00\UT\ on 19 January 2026. Shading marks 19:03--19:08\UT. The gap at 19:30:50\UT\ is the rejected spectrum; other gaps mark values removed by the screening rules of Sect.~\ref{sec:data}.}
\label{fig:swe1h}
\end{figure}

Following \cite{Bora2019}, $\beta=2\mu_0nk_BT_\perp/B^2$, $V_A=B/\sqrt{\mu_0nm_p}$, $\omega_{ci}=eB/m_p$, $\lambda_i=V_A/\omega_{ci}$, $r_L=W_\perp/\omega_{ci}$ and $a_p=p_\parallel/p_\perp-1$ were computed for each SWE spectrum (Figs.~\ref{fig:swe2d} and \ref{fig:swe1h}, Table~\ref{tab:plasma}; Appendix~\ref{app:pipeline}, step 5, and Appendix~\ref{app:d4}). In C1 the plasma is hot but magnetically dominated, with $T_\perp=(2.2$--$5.1)\times10^6$\,K, $\beta=0.37$--0.75, $V_A=317$--336\,km\,s$^{-1}$, $\lambda_i=65$--76\,km and $r_L=42$--60\,km. The pulse FWHMs correspond to 1.9--15.6 gyroperiods (Table~\ref{tab:pulses}). Taylor's hypothesis \cite{taylor1938} applies here, since $V_{sw}\approx980$\,km\,s$^{-1}$ exceeds the fast-mode speed for perpendicular propagation ($\sqrt{V_A^2+c_s^2}\approx360$--430\,km\,s$^{-1}$ in the three C1 spectra, with $T_e=10^5$\,K, i.e.\ $\approx$390\,km\,s$^{-1}$) by a factor of $\approx$2.5, so the same durations correspond to 2.7--22.5$\times10^3$\,km, i.e.\ 40--320\,$\lambda_i$.

\begin{table}[!t]
\caption{Proton parameters from the screened SWE data, with $B_{\rm rms}$ from the MFI H2 field over each spectrum: medians for the upstream wind, the sheath hour and the ejecta; range over the three C1 spectra.}
\label{tab:plasma}
\centering
\footnotesize
\setlength{\tabcolsep}{3.5pt}
\begin{tabular}{@{}lcccc@{}}
\toprule
Parameter & Upstream & C1 spectra & Sheath & Ejecta \\
 & (19 Jan 17:00--18:55\UT) & (19:06--19:10\UT) & (19:00--20:00\UT) & (20 Jan 00:00--06:00\UT) \\
\midrule
$V_{sw}$ (km\,s$^{-1}$)       & 445   & 927--1023  & 1120 & 935 \\
$n$ (cm$^{-3}$)               & 3.2   & 8.9--12.4  & 19.2 & 4.5 \\
$T_\perp$ ($10^5$\,K)         & 0.75  & 22--51     & 60   & 0.14 \\
$B_{\rm rms}$ (nT)            & 7.3   & 43--54     & 30   & 45 \\
$\beta$                       & 0.16  & 0.37--0.75 & 5.6  & 0.001 \\
$V_A$ (km\,s$^{-1}$)          & 91    & 317--336   & 155  & 484 \\
$\lambda_i$ (km)              & 128   & 65--76     & 52   & 107 \\
$r_L$ (km)                    & 50    & 42--60     & 110  & 3.3 \\
$\omega_{ci}$ (rad\,s$^{-1}$) & 0.70  & 4.2--5.2   & 2.85 & 4.36 \\
$a_p$                         & $-0.01$ & $-0.28$, $-0.52$ & $-0.01$ & 0.30 \\
\botrule
\end{tabular}
\end{table}

\subsection{Stage 3: discrimination tests}\label{sec:stage3}

The three tests are steps 13--15 of Appendix~\ref{app:pipeline}, and their equations are given in Appendix~\ref{app:stage3}.

\textbf{T1, mirror threshold.} Eq.~(\ref{eq:mirror}) gives 0.17 and 0.40 for the two C1 spectra with a reliable anisotropy, so C1 is mirror-stable. Over 19:00--21:00\UT\ the threshold is exceeded in only 4 of the 36 spectra with a reliable anisotropy (19:45, 19:50, 20:37 and 20:42\UT; maximum 3.99), all of them in the high-$\beta$ sheath outside C1. The last of these comes just before C4, whose own three spectra give 0.05--0.59.

\textbf{T2, $\Bmag$--density correlation.} In \cite{khusroo2026} this test was already interval-averaged, because the CIS cadence is comparable to the pulse durations. With only three SWE spectra in C1, even an interval average is not possible here. Over the sheath as a whole (19:00--21:00\UT, 51 spectra) the correlation is weak and not significant ($r=+0.16$, $p=0.27$), as in Cluster SC24.

\textbf{T3, rotation coherence.} The ratio of net to total rotation in the $L$--$M$ plane is 0.003 at full resolution (0.09 with 1-s averages): the field oscillates without any net rotation, as in both Cluster intervals.

\subsection{Controls and surrogate test}\label{sec:controls}

Table~\ref{tab:controls} summarises the outcome of the pipeline in all six windows. Candidate selection and the wavelet test find candidates everywhere, because the wavelet background is set by each window's own turbulence. What differs from window to window is the nature of the pulses. In the upstream wind and the ejecta the pulses are small (median prominence 0.38 and 0.04 of $\langle\Bmag\rangle$) and transverse ($\theta_{LB_0}=70$--$90^\circ$); none is compressive, so both controls fail D2, and the upstream field also rotates more coherently (T3 $=0.32$). In C2 none of the six pulses and in C3 only two of seven are compressive, the rest being mostly transverse. In C4, by contrast, seven of the eight pulses are compressive and almost exactly field-aligned ($\theta_{LB_0}=0$--$3^\circ$, $r=1.00$), with amplitudes of 0.4--1.1 $\langle\Bmag\rangle$, so the magnetic diagnostics alone do not separate C4 from C1. At $\beta\approx2.5$, however, and next to a mirror-unstable spectrum, these field-aligned compressions are equally consistent with mirror modes, and C4 is therefore classed as unresolved.
Within the sheath, then, the classification of C1 rests on its plasma state ($\beta<1$, mirror-stable) together with its magnetic signatures; the magnetic signatures on their own would not be enough.

\begin{table}[!t]
\caption{The framework pipeline applied to the analysis window C1 and five control windows of 250\,s each. Candidates: merged maxima with prominence $\ge1$\,nT and FWHM $\ge1.5$\,s, out of all maxima with prominence $\ge1$\,nT; pulses: number passing the wavelet test; compressive: pulse-by-pulse MVA with $\theta_{LB_0}<30^\circ$ and $r\ge0.8$; prominence relative to the window-mean $\Bmag$; T3: rotation-coherence ratio of the window; $\beta$ and T1 from the SWE spectra in or nearest each window.}
\label{tab:controls}
\centering
\footnotesize
\begin{tabular}{@{}L{0.13\textwidth}ccccccL{0.2\textwidth}@{}}
\toprule
Window & $\langle\Bmag\rangle$ (nT) & Candidates & Pulses & Compressive & Prom./$\langle\Bmag\rangle$ & T3 & $\beta$; T1 \\
\midrule
Upstream & 8.8  & 2/16  & 1 & 0 & 0.38 & 0.32  & 0.13; stable \\
C1       & 41.9 & 26/272 & 7 & 4 & 1.22 & 0.003 & 0.37--0.75; stable \\
C2       & 32.4 & 16/160 & 6 & 0 & 0.48 & 0.030 & 2.1; --- \\
C3       & 26.1 & 22/199 & 7 & 2 & 0.67 & 0.031 & 2.2--8.2; stable \\
C4       & 36.1 & 21/135 & 8 & 7 & 0.77 & 0.062 & 1.9--3.2; stable, adjacent spectrum unstable \\
Ejecta   & 62.4 & 7/12  & 4 & 0 & 0.04 & 0.018 & 0.02--0.04; stable \\
\botrule
\end{tabular}
\end{table}

The surrogate test shows what in C1 is not random. The surrogates give as many candidates as the data (a mean of 21 after merging, against 26 observed) and as many significant pulses (a mean of 11, against 7), so candidate counts reflect the spectrum rather than coherent structure. They also produce, on average, 16 candidates above the 95\% level, against 23 observed, which means that the 95\% level on its own cannot identify individual pulses. Strong pulses, on the other hand, are clearly in excess: 13 candidates exceed 10 times the background, against 5.3 in the surrogates ($p=0.005$). The strength of the observed pulses differs as well. Their median and maximum powers, 23 and 41 times the background, exceed those of all 200 surrogates (surrogate 95th percentiles 14 and 28; $p=0.005$, the smallest value this test can give). A stationary linear random process with the same spectrum and amplitude distribution therefore does not reproduce the C1 pulses as a set, which points to phase-coherent, localised structures. Put simply, the scrambled copies contain as many bumps as the data, and many of them pass the usual 95\% test, so counting peaks cannot separate structure from turbulence. What the copies do not reproduce is the strength of the train: none of the 200 copies contains pulses as strong as the observed ones, either on average or at the maximum. Individually, P6 is stronger than any pulse in any copy; P1--P3 are stronger than 98\% of the surrogate pulses but are matched by the strongest pulse in about one copy in five; and P4, P5 and P7 are no stronger than chance bumps. The train as a whole is therefore unlikely to be turbulence, whereas its weaker members cannot be confirmed one by one.

Table~\ref{tab:compare} compares the outcome of every stage with the Cluster results.

\begin{table}[!t]
\caption{Outcome of the framework for the two Cluster II intervals \cite{khusroo2026} and for WIND window C1. Cluster amplitudes are $\Delta B/B_{\rm bg}$ of all candidates; WIND amplitudes and durations refer to the seven significant pulses.}
\label{tab:compare}
\centering
\footnotesize
\begin{tabular}{@{}L{0.24\textwidth}L{0.2\textwidth}L{0.2\textwidth}L{0.3\textwidth}@{}}
\toprule
 & Cluster SC24 (16 Mar 2015, magnetosheath) & Cluster SC25 (23 Apr 2023, magnetosheath) & WIND C1, this work (19 Jan 2026, ICME sheath at L1) \\
\midrule
Interval & 10\,min & 12\,min & 4.2\,min \\
Stage 1: maxima / candidates & 115 / 59 & 182 / 120 & 272 / 26 (74 / 22 with Cluster thresholds) \\
Candidates per minute & 5.9 & 10.0 & 6.2 \\
Amplitude, range (median) & 1.9--39\% (10.6\%) & 1.8--36\% (9.2\%) & Prom./$\langle\Bmag\rangle$ 0.98--1.82 (1.22), P1--P7 \\
$\Delta t/T_{ci}$ range (median) & 1.02--16.9 (2.71) & 1.02--26.8 (3.62) & 1.9--15.6 (7.1), P1--P7 \\
D2 hodograms & Bounded, non-elliptical & Bounded, non-elliptical & Bounded, non-elliptical; 4/7 pulses compressive along $\mathbf B_0$ \\
D3 spectrum & Broadband & Broadband & Broadband; robust ion-scale break, $f_b\approx0.95$--$1.2\,f_{ci}$ \\
T1 mirror threshold exceeded & 0/69 (max 0.80) & 0/81 (max 0.61) & 0/2 in C1 (max 0.40) \\
T2 $r(\Bmag,n)$ & $+0.12$ ($p=0.34$), interval & $-0.19$ ($p=0.087$), interval & Sheath only: $+0.16$ ($p=0.27$) \\
T3 rotation coherence & 0.111 & 0.016 & 0.003 \\
Surrogate null test & --- & --- & Pulse power exceeds all 200 surrogates ($p=0.005$) \\
Controls & --- & --- & Upstream, ejecta rejected; C2, C3 mostly non-compressive; C4 unresolved \\
\botrule
\end{tabular}
\end{table}

%% ===========================================================================
\section{Discussion}\label{sec:disc}
%% ===========================================================================

\subsection{Transferability and specificity of the framework}\label{sec:transfer_disc}

The framework transferred to single-spacecraft solar-wind data once its Stage 1 thresholds were adapted to the WIND magnetometer and the sheath plasma (Sect.~\ref{sec:transfer}). The adaptation does not drive the result, since the original Cluster thresholds recover the same seven pulses, and the Stage 2 diagnostics and tests T1 and T3 were satisfied in C1. Two elements did not transfer fully: the $\Bmag$--density test (T2), which with only three SWE spectra in C1 could be evaluated only over the whole sheath, where it is inconclusive, and the electron-scale comparison, which is not needed for pulses that are 40--320\,$\lambda_i$ wide (Sect.~\ref{sec:ionscale}).

The controls and the surrogate test show what each part of the framework contributes. Candidate selection and the wavelet test are sensitive but not specific: they find candidates in any turbulent field, surrogate data included. Specificity comes from the amplitude of the pulses relative to the field, from their compressibility (D2) and from the strength of their localised power compared with random-phase surrogates; together, these criteria reject the upstream wind and the ejecta. Inside the sheath, however, telling MS solitary structures from mirror modes depends on the plasma criterion, $\beta<1$ and the mirror test. In the Cluster magnetosheath intervals these roles could not be separated, because the plasma was never mirror-unstable \cite{khusroo2026}. The solar-wind test therefore shows that the magnetic diagnostics are necessary but that the plasma criterion is decisive.

This also identifies the weakest part of the present result. The plasma state of C1 rests on three 92-s spectra, during which $\Bmag$ varies between $\approx$1 and 79\,nT and the field reverses direction, so $T_\perp$ and $T_\parallel$ are averages over changing field directions. The value $\beta<1$ is robust, as all three spectra give 0.37--0.75, but the anisotropy, and with it the margin of the mirror test, is less certain. The classification of C1 is therefore conditional on the anisotropy measured in its two reliable spectra.

The adaptation also shows which thresholds carry over from one environment to another. The solar-wind sheath differs from the near-Earth magnetosheath in flow speed, field strength and fluctuation level, so fixed amplitude thresholds in nT need adjusting. Thresholds expressed in ion-scale units (gyroperiods) or relative to the local turbulence (wavelet significance) carry over directly, and they are the natural form for applying the framework across missions.

\subsection{Comparison with earlier observations}\label{sec:compare_lit}

The C1 result is consistent with earlier observations of compressive solitary structures. In the slow solar wind, Perrone et al.\ \cite{perrone2016} found magnetic solitons in plasma with $\beta_p\approx1.2$ and nearly isotropic ions, below the mirror threshold, propagating at speeds of the order of the fast-mode or proton thermal speed, and concluded that they could not be explained by the mirror instability. Those solitons were small ($\delta B/B_0\approx0.05$) and 5--6 proton gyroradii wide, whereas the C1 pulses are large-amplitude and wider, so the two sets of structures are similar in plasma state rather than in size. Ion-scale solitary structures in plasma with $\beta\lesssim1$ have also been recorded in large numbers by Solar Orbiter and Parker Solar Probe \cite{yang2025}, so the C1 pulses belong to a class of structures seen across the inner heliosphere. The polarity of the C1 pulses is a further argument against mirror modes: in ICME sheaths, mirror modes occur almost exclusively as dips \cite{alalahti2018}, whereas the C1 pulses are enhancements. Mirror structures can persist below the linear instability threshold, so mirror stability on its own does not exclude them; below threshold, however, they appear predominantly as dips, whereas peaks are found mainly in mirror-unstable plasma \cite{genot2009}. The combination of mirror stability and positive polarity in C1 therefore argues against a mirror-mode origin more strongly than either property alone. Finally, the objection that Hall-MHD is not valid at high $\beta$, where the ion gyroradius exceeds the inertial length \cite{pokhotelov2005,passot2006}, does not apply to C1, where $r_L=42$--60\,km is smaller than $\lambda_i=65$--76\,km (Sect.~\ref{sec:plasma}).

\subsection{Physical interpretation}\label{sec:interp}

The structures in C1 have the properties the framework attributes to MS solitary structures: they are compressive, localised, non-periodic and phase-coherent; they last 2--16 proton gyroperiods and are not coherently polarised; they are embedded in a broadband spectrum that steepens at ion scales; and they occur in a mirror-stable plasma. Magnetic holes are ruled out because the structures are enhancements, flux ropes by the absence of coherent rotation, and narrowband ion waves by the absence of spectral peaks. Transmitted shock structures such as SLAMS \cite{schwartz1992} are typical of quasi-parallel shocks, so the oblique-to-quasi-perpendicular geometry found here ($\theta_{Bn}\approx65$--$70^\circ$) makes them less likely, although the lowest coplanarity estimates fall below $45^\circ$. C1 also lies just behind the second discontinuity at 19:00:15\UT, and a contribution from the compressed plasma associated with it cannot be excluded with single-spacecraft data.

The pulses form an aperiodic train, which is consistent with, but does not by itself demonstrate, the FLR mechanism of \cite{Bora2019}. The FLR term scales as $r_L/L$ (Eq.~\ref{eq:flr}), which for the C1 pulses is only $\approx$0.002--0.02, so FLR effects are expected to be weak at the observed widths, and other processes in the turbulent sheath could also produce aperiodic spacing. Hall dispersion is weak at these widths as well, since $k\lambda_i\approx2\pi\lambda_i/L\approx0.02$--0.16, and a $\pm40\%$ uncertainty in $L$ from Taylor's hypothesis does not change this. Neither dispersive term of Eq.~(\ref{eq:ohm}) is therefore large at the observed scales, and these data do not show what limits the steepening of the pulses. The C1 pulses also differ from the idealised theory in two further respects. Their amplitudes ($\delta B/B_0\sim1$--2) lie far beyond the weakly nonlinear regime of KdV-type or Hall-MHD soliton theory, and the amplitude does not decrease with width as it would for a single KdV soliton. Their spatial widths, 40--320\,$\lambda_i$ under Taylor's hypothesis, are larger than the few $\lambda_i$ found for the Cluster solitons of \cite{Stasiewicz2003}; only the narrowest pulses, P1 and P6 ($\approx$40\,$\lambda_i$), approach ion scales, like the shortest subset of the Cluster candidates \cite{khusroo2026}. The C1 pulses are therefore best described as large-amplitude, coherent, compressive solitary structures with MS signatures, rather than as a quantitative match to any specific soliton solution.

Without density at the pulse scale, the structures cannot be assigned to the fast or the slow branch, and the general term magnetosonic is used. The train passed L1 within minutes of the shock, $\approx$25\,min before this plasma reached the magnetopause, so it was embedded in the sheath plasma that arrived at the time of the SC and the first step of the main phase. Whether such structures carry information useful for space-weather monitoring requires a statistical study of many sheaths.

\subsection{Limitations}\label{sec:limits}

The main limitation is the plasma cadence. At 92\,s it exceeds every pulse duration, which prevents the pulse-scale density test and the fast/slow distinction and limits the anisotropy, and hence the mirror test, to window averages from two reliable spectra. With a single spacecraft, propagation in the plasma frame is unknown and the spatial widths rest on Taylor's hypothesis; because $V_{sw}$ exceeds the fast-mode speed by a factor of only $\approx$2.5, the widths could differ by up to $\approx$40\% if the structures propagate at the fast-mode speed. At the observed widths the FLR term is small ($r_L/L\approx0.002$--0.02), so the aperiodicity of the train cannot be attributed to FLR effects alone. The shock Mach numbers are unknown and the geometry of the second discontinuity is undetermined. Finally, the result concerns one event and a 4-min window.

%% ===========================================================================
\section{Implications for future heliospheric missions}\label{sec:future}
%% ===========================================================================

The controls show that inside a high-$\beta$ sheath it is the plasma criterion that decides between MS solitary structures and mirror modes. The density test, the one element of the framework that failed to transfer, is the most direct form of that criterion, and what limits it is instrumentation, not method. WIND/SWE builds one spectrum every $\approx$92\,s because its Faraday cups step through one energy window per 3-s spacecraft rotation \cite{ogilvie1995,kasper2006}. Table~\ref{tab:missions} compares the ion cadence of current missions with the shortest pulse observed here (P6, FWHM 2.8\,s). The decisive tests for MS solitary structures are the phase of the density relative to $\Bmag$ and the propagation velocity in the plasma frame. Stasiewicz \& Cheng \cite{stasiewicz2009} could show that magnetosheath structures propagate rather than convect only because they had simultaneous measurements from separated spacecraft. Both tests need sub-second plasma moments, at $\le$0.5\,s to resolve the shortest pulses with five samples, and the second also needs several spacecraft separated by $\sim$100\,km to $\sim10^4$\,km, the range from ion scales to the pulse widths found here. Solar Orbiter and Parker Solar Probe already measure ions at or below 1\,s, which allowed ion-scale solitary structures to be characterised with plasma data \cite{yang2025}, but each is a single spacecraft and both operate far from L1. HelioSwarm \cite{klein2023} will provide multi-point baselines in the near-Earth solar wind. A comparable capability at L1, with burst modes triggered by shocks or large compressions, would allow MS solitary structures in storm-driving sheaths to be fully characterised.

\begin{table}[!t]
\caption{Ion (plasma) cadence of selected missions compared with the shortest pulse in C1 (P6, FWHM 2.8\,s). For Parker Solar Probe (PSP) the two values refer to the Solar Probe Cup (SPC, encounter mode) and to SPAN-I.}
\label{tab:missions}
\centering
\footnotesize
\setlength{\tabcolsep}{3.5pt}
\begin{tabular}{@{}lllcl@{}}
\toprule
Mission / instrument & Region & Ion cadence & Samples across 2.8\,s & Multi-point \\
\midrule
WIND / SWE \cite{ogilvie1995} & L1 & 92\,s & 0.03 & No \\
Aditya-L1 / ASPEX-SWIS \cite{kumar2025swis} & L1 & 5\,s & 0.6 & No \\
Solar Orbiter / SWA-PAS \cite{owen2020swa,louarn2026} & 0.3--1\,au & 1\,s; 2--4\,Hz bursts & 3--11 & No \\
PSP / SPC; SPAN-I \cite{case2020spc,livi2022span} & 0.05--0.7\,au & 0.22\,s; 1.7--7\,s & 13; 0.4--1.6 & No \\
MMS / FPI \cite{pollock2016} & Magnetosphere, sheath & 0.15\,s (burst) & 19 & Yes, 4 spacecraft \\
HelioSwarm (planned) \cite{klein2023} & Near-Earth solar wind & --- & --- & Yes, 9 spacecraft \\
\botrule
\end{tabular}
\end{table}

%% ===========================================================================
\section{Conclusions}\label{sec:concl}
%% ===========================================================================

The multi-diagnostic framework of \cite{khusroo2026}, developed with Cluster II in the near-Earth magnetosheath, was validated in solar-wind plasma with single-spacecraft WIND data in an ICME sheath at L1. Its Stage 1 thresholds were adapted to the solar-wind instruments and plasma, and the original thresholds recover the same pulses.

In the magnetically dominated window behind an oblique shock ($\beta=0.37$--0.75, $\theta_{Bn}\approx65$--$70^\circ$), the framework identifies an aperiodic train of seven large-amplitude compressive pulses. Their localised wavelet power exceeds that of all 200 phase-randomised surrogates ($p=0.005$), so they are not reproduced by random-phase fluctuations, and four of them (P1, P2, P3 and P6) individually exceed the 95th percentile of the surrogate pulses. Every criterion that can be evaluated at the scale of the analysis window is satisfied: four of the seven pulses are compressive along the local field, the field shows no coherent rotation (rotation-coherence ratio 0.003), the spectrum breaks robustly at ion scales ($f_b\approx0.95$--1.2\,$f_{ci}$), and both spectra with a reliable anisotropy are mirror-stable. The observations are therefore consistent with MS solitary structures in an ICME sheath at L1.

The framework also discriminates. It rejects the upstream solar wind and the magnetic ejecta and finds few compressive pulses in two high-$\beta$ sheath windows, while in a third high-$\beta$ window field-aligned compressions cannot be separated from mirror modes. Inside the sheath the plasma criterion is therefore decisive, and candidate counts alone carry little information about coherence.

Thresholds expressed in gyroperiods and relative to the local turbulence carry over between environments. The main remaining limit is instrumental: the 92-s plasma cadence rules out the pulse-scale density test, which makes a case for high-cadence, multi-point plasma measurements on future heliospheric missions. Because the structures were detected at L1 about 25\,min before the same plasma reached the magnetopause, a statistical study of many sheaths would show whether they are useful for space-weather monitoring.

\section{Acknowledgements}
The authors express their sincere gratitude to the NASA Coordinated Data Analysis Web (CDAWeb) for providing access to the WIND Magnetic Field Investigation (MFI) and Solar Wind Experiment (SWE) data used throughout this study. The authors also acknowledge the World Data Center for Geomagnetism, Kyoto (WDC Kyoto), and the GFZ Helmholtz Centre for Geosciences for providing the Dst and Kp geomagnetic indices used to characterise the storm-time conditions of the event, and the SOHO/LASCO team and the NASA CCMC Space Weather Database Of Notifications, Knowledge, Information (DONKI) for information on the coronal mass ejection. M.K. gratefully acknowledges support from the ongoing ISRO Research Project (Proposal No. RAC-S/GU/2024/4/51), under which this work was carried out as part of the ISRO RAC-S@GU programme. The authors acknowledge the assistance of Claude (Anthropic) with parts of the analysis code and language editing; all results and interpretations were verified by the authors, who take full responsibility for the content of this publication.

\section{Declarations}
 
\subsection{Funding}
 
This work was supported by the Indian Space Research Organisation (ISRO) under the ISRO RAC-S@GU Research Project (Proposal No. RAC-S/GU/2024/4/51).
 
\subsection{Conflict of Interest}
 
The authors declare that they have no competing interests.
 
\subsection{Ethical Approval}
 
Not applicable. This study does not involve human participants or animals.
 
\subsection{Consent to Participate}
 
Not applicable. This study does not involve human participants.
 
\subsection{Consent to Publish}
 
Not applicable. This manuscript does not contain data, images or other information relating to any individual person.
 
\subsection{Data Availability}
 
The datasets analysed during the current study are publicly available. WIND Magnetic Field Investigation (MFI, WI\_H2\_MFI) and Solar Wind Experiment (SWE, WI\_H1\_SWE) data were obtained from NASA CDAWeb (https://cdaweb.gsfc.nasa.gov). The Dst index was obtained from the World Data Center for Geomagnetism, Kyoto (https://wdc.kugi.kyoto-u.ac.jp), and the Kp index from the GFZ Helmholtz Centre for Geosciences (https://kp.gfz.de). Information on the coronal mass ejection was obtained from the NASA CCMC DONKI database and SOHO/LASCO.

\subsection{Materials Availability}
 
Not applicable.
 
\subsection{Code Availability}
 
The analysis scripts developed for this study are custom research codes and are not publicly available. They may be made available from the corresponding author upon reasonable request.
 
\subsection{Author Contributions}
 
M. Khusroo conceived the study, adapted the observational framework of \cite{khusroo2026} to WIND data, performed the data analysis, interpreted the results, generated the figures, and prepared the manuscript. B. Singh contributed to data processing, validation of the analysis, scientific discussions, and manuscript review. K. Shandilya contributed to scientific discussions, data analysis and proof reading. All authors read and approved the final manuscript.

%% ===========================================================================
\begin{appendices}
\section{Analysis pipeline}\label{app:pipeline}

Tables~\ref{tab:pipeline} and \ref{tab:pipeline2} list the steps of the analysis code in the order in which they are applied: steps 1--5 prepare the data, steps 6--15 apply the framework and steps 16--19 test it. The same code, with the same parameters, was run on every window and every surrogate. All steps use NumPy and SciPy \cite{virtanen2020}; the wavelet transform uses PyWavelets, and the CDF files are read with \texttt{cdflib}.

\begin{table}[!ht]
\caption{Steps of the analysis code. $\Delta t=0.092$\,s is the MFI sampling interval.}
\label{tab:pipeline}
\centering
\footnotesize
\begin{tabular}{@{}lL{0.17\textwidth}L{0.53\textwidth}L{0.19\textwidth}@{}}
\toprule
 & Step & Operation and parameters & Purpose \\
\midrule
\multicolumn{4}{@{}l}{\emph{Data preparation}}\\
1 & MFI fill values & Samples with $|B_i|\ge10^4$\,nT removed (none in C1) & Exclude missing data \\
2 & MFI gaps & Steps $>1.5\,\Delta t$ bridged by linear interpolation onto a uniform 0.092-s grid (7 gaps, 0.61\%) & Uniform series for the wavelet and PSD \\
3 & MFI range changes & Range switches located from the \texttt{RANGE} variable; $\Bmag$ compared with adjacent samples (6 switches, no offsets) & Exclude instrumental steps \\
4 & SWE screening & Rule~1: reject a spectrum if fit flag $\le2$ and fit and moments differ ($N$ ratio outside 1/3--3 or $|\Delta V|>400$\,km\,s$^{-1}$). Rule~2: reject $W<5$\,km\,s$^{-1}$, $\sigma_W/W>0.5$, $\sigma(T_\parallel/T_\perp)>100\%$ or $T_\perp/T_\parallel\notin[0.1,10]$ & Exclude unreliable fits \\
5 & Plasma parameters & $\beta$, $\beta_\perp$, $V_A$, $\omega_{ci}$, $\lambda_i$, $r_L$, $a_p$ per spectrum, with $B=\sqrt{\langle B^2\rangle}$ over the 92-s spectrum & Plasma state (D4, T1) \\
\midrule
\multicolumn{4}{@{}l}{\emph{Framework: Stage 1}}\\
6 & Peak detection & Local maxima of $\Bmag$ with prominence $\ge1$\,nT (\texttt{find\_peaks}) & Candidate pulses \\
7 & Width & FWHM from \texttt{peak\_widths} at half prominence; keep FWHM $\ge1.5$\,s ($\approx1\,T_{ci}$) & Ion-scale duration \\
8 & Merging & Adjacent maxima merged if the dip between them is $<50\%$ of the larger prominence, or if their wavelet maxima lie within 0.5 periods with periods within a factor 1.5 & Count each structure once \\
\botrule
\end{tabular}
\end{table}

\begin{table}[!ht]
\caption{Table~\ref{tab:pipeline}, continued.}
\label{tab:pipeline2}
\centering
\footnotesize
\begin{tabular}{@{}lL{0.17\textwidth}L{0.53\textwidth}L{0.19\textwidth}@{}}
\toprule
 & Step & Operation and parameters & Purpose \\
\midrule
\multicolumn{4}{@{}l}{\emph{Framework: Stage 2}}\\
9 & D1 wavelet & Mexican-hat CWT, scales 1--200 (periods 0.4--74\,s); power $|W|^2/s$ for $W>0$; cone of influence $\sqrt2/4$ & Localised pulse power \\
10 & D1 significance & Pulse power at periods of 1--4 FWHM must exceed 25\% of the strongest pulse and $3.84\times$ the time-mean background power (95\% of $\chi^2_1$) over the 26\,min 40\,s from the window start & Pulses above the turbulence \\
11 & D2 MVA & MVA of the window and of each pulse (FWHM plus 0.5 FWHM each side); class from angle $\theta_{LB_0}$ and $r(B_L,\Bmag)$: compressive if $\theta<30^\circ$ and $r\ge0.8$, mixed if $\theta<45^\circ$, otherwise transverse & Compressibility and polarisation \\
12 & D3 PSD & Welch PSD, Hann segments of 512 samples, 50\% overlap; spin tone (0.32\,Hz) and three harmonics masked; single and broken power laws fitted over $3/T_{\rm seg}$ to 0.8 Nyquist; compared by BIC & Ion-scale spectral break \\
\midrule
\multicolumn{4}{@{}l}{\emph{Framework: Stage 3}}\\
13 & T1 mirror test & $\beta_\perp(T_\perp/T_\parallel-1)>1$ for each SWE spectrum in the window & Exclude mirror modes \\
14 & T2 $\Bmag$--density & Pearson correlation of $\Bmag$ (averaged per spectrum) with density over the sheath (19:00--21:00\UT) & Mirror-mode discrimination (sheath average) \\
15 & T3 rotation coherence & Angle of $\mathbf B$ in the $L$--$M$ plane, unwrapped; ratio of net to total rotation & Coherent polarisation or not \\
\midrule
\multicolumn{4}{@{}l}{\emph{Validation}}\\
16 & Control windows & Steps 6--15 applied to the upstream wind, C2--C4 and the ejecta (250\,s each); $\beta$ and T1 from the spectra of each candidate window (Sect.~\ref{sec:event}) & Specificity \\
17 & IAAFT surrogates & 200 surrogates of $\Bmag$ in C1 (100 iterations each) keeping the power spectrum and amplitude distribution; steps 6--10 applied with the observed background & Null test \\
18 & Significance & $p=(k+1)/(N+1)$ with $k$ surrogates at least as extreme; pulse level: 95th percentile of the pulses accepted in the surrogates ($19.9\times$ background), and the fraction of surrogates whose strongest pulse is at least as strong (correction for seven tests \cite{westfall1993}) & Window- and pulse-level significance \\
19 & Shock normal & Magnetic coplanarity with upstream averages of 1--6\,min ending 18:58:00 and downstream averages of 20--80\,s starting 18:58:35 (36 combinations); MVA over 18:57:55--18:58:40; $\theta_{Bn}$ from the 5-min upstream field & Shock geometry \\
\botrule
\end{tabular}
\end{table}

\section{Equations of the diagnostics}\label{app:equations}

This appendix collects the equations evaluated by the analysis code (Appendix~\ref{app:pipeline}), together with the source of each.

\subsection{Stage 1: prominence, width and gyroperiod}\label{app:stage1}
Peaks are found with \texttt{scipy.signal.find\_peaks} \cite{virtanen2020}. The prominence of a peak at sample $k$ is its height above the higher of the two lowest points between it and the nearest higher peak on either side,
\begin{equation}
p_k=\Bmag_k-\max\!\left(\min_{\rm left}\Bmag,\;\min_{\rm right}\Bmag\right).
\label{eq:prom}
\end{equation}
The FWHM $\Delta t$ is the width of the peak at the level $\Bmag_k-p_k/2$ (\texttt{peak\_widths}, linear interpolation between samples). The proton gyroperiod is $T_{ci}=2\pi m_p/(eB)$ \cite{baumjohann1996}, as in Eq.~(\ref{eq:stage1}) \cite{khusroo2026}.

\subsection{D1: wavelet power and significance}\label{app:d1}
For the uniformly sampled series $x_n=\Bmag(n\,\delta t)-\overline{\Bmag}$, the discrete wavelet transform is \cite{Torrence1998}
\begin{equation}
W_n(s)=\sum_{n'=0}^{N-1}x_{n'}\,\sqrt{\frac{\delta t}{s}}\;\psi^{*}\!\left[\frac{(n'-n)\,\delta t}{s}\right],
\label{eq:dwt}
\end{equation}
with the Mexican-hat wavelet of Eq.~(\ref{eq:cwt}), the derivative-of-Gaussian wavelet of order 2 \cite{Torrence1998}. The equivalent Fourier period is $\lambda\approx4s$ (PyWavelets; $\lambda=2\pi s/\sqrt{5/2}=3.97s$ in \cite{Torrence1998}). Scales $s=(1$--$200)\,\delta t$ give periods of 0.37--74\,s. Values within $\sqrt2\,s$ of either end of the series (the cone of influence \cite{Torrence1998}) are excluded. Following \cite{liu2007}, the power is rectified by dividing by the scale,
\begin{equation}
P_n(s)=\frac{|W_n(s)|^2}{s},
\label{eq:rectified}
\end{equation}
and, for pulses, only $W_n(s)>0$ (positive excursions of $\Bmag$) is kept. The background is the time-averaged power over the background interval of $N_{\rm bg}$ samples outside the cone of influence \cite{Torrence1998},
\begin{equation}
\overline{P}(s)=\frac{1}{N_{\rm bg}}\sum_{n}P_n(s).
\label{eq:global}
\end{equation}
For a real wavelet, $P_n(s)/\overline{P}(s)$ is distributed as $\chi^2_1$ \cite{Torrence1998}, so a pulse is significant at the 95\% level when
\begin{equation}
\frac{P_n(s)}{\overline{P}(s)}>\chi^2_{1}(0.95)=3.84 .
\label{eq:sig}
\end{equation}
Because sheath turbulence is intermittent, the $\chi^2_1$ level is exceeded by random-phase surrogates as well; individual pulses are therefore tested against the surrogate distribution (Sect.~\ref{sec:controls}).

\subsection{D2: minimum variance analysis}\label{app:d2}
For $K$ field vectors $\mathbf B^{(k)}$, the magnetic variance matrix is \cite{Sonnerup1967,sonnerup1998}
\begin{equation}
M_{ij}=\langle B_iB_j\rangle-\langle B_i\rangle\langle B_j\rangle ,\qquad i,j=x,y,z,
\label{eq:mvamat}
\end{equation}
and its eigenvalues $\lambda_L\ge\lambda_M\ge\lambda_N$ and eigenvectors $\hat{\mathbf e}_L,\hat{\mathbf e}_M,\hat{\mathbf e}_N$ solve $M\hat{\mathbf e}=\lambda\hat{\mathbf e}$. The statistical angular uncertainty of eigenvector $i$ towards $j$ is \cite{sonnerup1998}
\begin{equation}
|\Delta\varphi_{ij}|=\sqrt{\frac{\lambda_N}{K-1}\,\frac{\lambda_i+\lambda_j-\lambda_N}{(\lambda_i-\lambda_j)^2}} .
\label{eq:mvaerr}
\end{equation}
For each pulse, the angle between the maximum-variance direction and the local mean field $\mathbf B_0=\langle\mathbf B\rangle$ is
\begin{equation}
\theta_{LB_0}=\arccos\frac{|\hat{\mathbf e}_L\cdot\mathbf B_0|}{|\mathbf B_0|},
\label{eq:thetaLB}
\end{equation}
and $r(B_L,\Bmag)$ is the Pearson correlation coefficient of $B_L=\mathbf B\cdot\hat{\mathbf e}_L$ with $\Bmag$.

\subsection{D3: power spectral density}\label{app:d3}
The series is divided into $K$ segments of $N=512$ samples overlapping by 50\%, each multiplied by a Hann window $w_n$, and the periodograms are averaged \cite{Welch1967}:
\begin{equation}
S(f_j)=\frac{2}{K f_s U}\sum_{k=1}^{K}\left|\sum_{n=0}^{N-1}w_n\left[x_k(n)-\bar x_k\right]e^{-2\pi i jn/N}\right|^2,\qquad U=\sum_{n=0}^{N-1}w_n^2 .
\label{eq:welch}
\end{equation}
For a Hann window with 50\% overlap, the equivalent number of degrees of freedom is $\nu\approx36K^2/(19K-1)$ \cite{Welch1967,percival1993} ($\nu\approx21$ for $K=11$), and the 95\% confidence interval is $\nu S/\chi^2_\nu(0.975)\le S_{\rm true}\le\nu S/\chi^2_\nu(0.025)$ \cite{percival1993}. The $\Bmag$ spectrum is fitted in $\log S$ with a single power law $S=Af^{\alpha}$ and with a broken power law \cite{leamon1998,alexandrova2013}
\begin{equation}
S(f)=\begin{cases}A f^{\alpha_1}, & f<f_b,\\ A f_b^{\alpha_1-\alpha_2}f^{\alpha_2}, & f\ge f_b .\end{cases}
\label{eq:bpl}
\end{equation}
Both are fitted by weighted least squares to the mean of $\log S$ in 30 logarithmically spaced frequency bins, each with standard error $\sigma_j$, and compared with the Bayesian information criterion \cite{schwarz1978},
\begin{equation}
\mathrm{BIC}=\chi^2+q\ln n ,\qquad \chi^2=\sum_{j=1}^{n}\left(\frac{\log S_j-\log S_{\rm model}(f_j)}{\sigma_j}\right)^2 ,
\label{eq:bic}
\end{equation}
where $n$ is the number of bins and $q$ the number of parameters (2 and 4). $\Delta\mathrm{BIC}>10$ is very strong evidence for the model with the lower BIC \cite{kassraftery1995}. The magnetic compressibility is $C=S_{\Bmag}/(S_{xx}+S_{yy}+S_{zz})$ (cf.\ \cite{kiyani2013}). Frequencies are converted to wavenumbers with Taylor's hypothesis \cite{taylor1938}, $k=2\pi f/V_{sw}$.

\subsection{D4: plasma parameters}\label{app:d4}
From the SWE thermal speeds $W=\sqrt{2k_BT/m_p}$ \cite{kasper2006} and the r.m.s.\ field $B$ over each spectrum \cite{baumjohann1996}:
\begin{equation}
\beta_\perp=\frac{2\mu_0nk_BT_\perp}{B^2},\quad V_A=\frac{B}{\sqrt{\mu_0nm_p}},\quad \omega_{ci}=\frac{eB}{m_p},\quad \lambda_i=\frac{V_A}{\omega_{ci}},\quad r_L=\frac{W_\perp}{\omega_{ci}},\quad a_p=\frac{W_\parallel^2}{W_\perp^2}-1 .
\label{eq:plasma}
\end{equation}

\subsection{Stage 3: T1, T2 and T3}\label{app:stage3}
T1 is Eq.~(\ref{eq:mirror}), the linear mirror-instability threshold \cite{hasegawa1969,southwood1993}. T2 is the Pearson coefficient $r$ between $\Bmag$ averaged over each spectrum and the density, with significance from
\begin{equation}
t=r\sqrt{\frac{n-2}{1-r^2}},
\label{eq:tstat}
\end{equation}
which follows Student's $t$ distribution with $n-2$ degrees of freedom. For T3 \cite{khusroo2026}, the angle of the field fluctuation in the $L$--$M$ plane, $\phi_j=\mathrm{atan2}(\delta B_{M,j},\delta B_{L,j})$, is unwrapped, and
\begin{equation}
R=\frac{|\phi_{\rm end}-\phi_{\rm start}|}{\sum_j|\phi_{j+1}-\phi_j|} .
\label{eq:coherence}
\end{equation}
$R\approx1$ indicates coherent rotation and $R\approx0$ oscillation.

\subsection{IAAFT surrogates and $p$-values}\label{app:iaaft}
Let $X_k$ be the discrete Fourier transform of the data $x_n$ and $x_{(1)}\le\dots\le x_{(N)}$ its sorted values. Starting from a random permutation $s^{(0)}$ of the data, each iteration \cite{schreiber1996} (i) imposes the observed spectral amplitudes while keeping the current phases,
\begin{equation}
\tilde S_k=|X_k|\,\frac{S_k^{(i)}}{|S_k^{(i)}|},
\label{eq:iaaft1}
\end{equation}
where $S_k^{(i)}$ is the transform of $s^{(i)}$, and (ii) after the inverse transform $\tilde s_n$, restores the observed amplitude distribution by rank ordering,
\begin{equation}
s^{(i+1)}_n=x_{(\mathrm{rank}\,\tilde s_n)} .
\label{eq:iaaft2}
\end{equation}
After 100 iterations each surrogate has the spectrum and value distribution of the data but random phases, which realises the null hypothesis of a stationary linear Gaussian process observed through a static monotonic transformation \cite{theiler1992,schreiber1996}. With $N_s=200$ surrogates, of which $k$ give a statistic at least as extreme as the data, the $p$-value is \cite{davison1997}
\begin{equation}
p=\frac{k+1}{N_s+1},
\label{eq:pvalue}
\end{equation}
so $p=1/201\approx0.005$ when $k=0$.

\subsection{Shock normal}\label{app:shock}
With $\mathbf B_u$ and $\mathbf B_d$ the mean upstream and downstream fields and $\Delta\mathbf B=\mathbf B_d-\mathbf B_u$, magnetic coplanarity gives \cite{colburn1966,schwartz1998}
\begin{equation}
\hat{\mathbf n}_{\rm MC}=\frac{(\mathbf B_d\times\mathbf B_u)\times\Delta\mathbf B}{|(\mathbf B_d\times\mathbf B_u)\times\Delta\mathbf B|},\qquad
\theta_{Bn}=\arccos\frac{|\mathbf B_u\cdot\hat{\mathbf n}|}{|\mathbf B_u|} .
\label{eq:coplanarity}
\end{equation}
The MVA normal is the minimum-variance eigenvector $\hat{\mathbf e}_N$ of Eq.~(\ref{eq:mvamat}) across the ramp \cite{sonnerup1998,schwartz1998}.

\end{appendices}

\backmatter

\bibliography{sn-bibliography}

@PREAMBLE{
 "\providecommand{\noopsort}[1]{}" 
 # "\providecommand{\singleletter}[1]{#1}%" 
}

@book{Chen1984,
  author    = {Chen, Francis F.},
  title     = {Introduction to Plasma Physics and Controlled Fusion},
  edition   = {Third},
  year      = {2015},
  publisher = {Springer},
  address   = {Cham},
  isbn      = {978-3-319-22308-7},
  doi       = {10.1007/978-3-319-22309-4}
}

@misc{noaascales,
  author = {{NOAA Space Weather Prediction Center}},
  title  = {{NOAA} Space Weather Scales},
  url    = {https://www.swpc.noaa.gov/noaa-scales-explanation},
  note   = {Accessed 26 December 2026}
}

@article{domingo1995,
  author  = {Domingo, V. and Fleck, B. and Poland, A. I.},
  title   = {The {SOHO} mission: an overview},
  journal = {Solar Physics},
  volume  = {162},
  pages   = {1--37},
  year    = {1995},
  doi     = {10.1007/BF00733425}
}

@article{brueckner1995,
  author  = {Brueckner, G. E. and Howard, R. A. and Koomen, M. J. and Korendyke, C. M. and Michels, D. J. and Moses, J. D. and others},
  title   = {The {Large Angle Spectroscopic Coronagraph (LASCO)}},
  journal = {Solar Physics},
  volume  = {162},
  pages   = {357--402},
  year    = {1995},
  doi     = {10.1007/BF00733434}
}

@misc{donki,
  author = {{NASA Community Coordinated Modeling Center}},
  title  = {Space Weather Database Of Notifications, Knowledge, Information ({DONKI})},
  url    = {https://kauai.ccmc.gsfc.nasa.gov/DONKI/},
  note   = {Accessed 26 December 2026}
}

@article{Matsumoto1994,
  author = {Matsumoto, H. and Kojima, H. and Miyatake, T. and Omura, Y. and Okada, M. and Nagano, I. and Tsutsui, M.},
  title = {Electrostatic solitary waves ({ESW}) in the magnetotail: {BEN} wave forms observed by {GEOTAIL}},
  journal = {Geophys. Res. Lett.},
  volume = {21},
  number = {25},
  pages = {2915--2918},
  year = {1994},
  doi = {10.1029/94GL01284}
}

@article{liu2007,
  author  = {Liu, Y. and Liang, X. S. and Weisberg, R. H.},
  title   = {Rectification of the bias in the wavelet power spectrum},
  journal = {J. Atmos. Ocean. Technol.},
  volume  = {24},
  number  = {12},
  pages   = {2093--2102},
  year    = {2007},
  doi     = {10.1175/2007JTECHO511.1}
}

@book{percival1993,
  author    = {Percival, D. B. and Walden, A. T.},
  title     = {Spectral Analysis for Physical Applications: Multitaper and Conventional Univariate Techniques},
  publisher = {Cambridge University Press},
  address   = {Cambridge},
  year      = {1993},
  doi       = {10.1017/CBO9780511622762}
}

@article{kassraftery1995,
  author  = {Kass, R. E. and Raftery, A. E.},
  title   = {Bayes factors},
  journal = {J. Am. Stat. Assoc.},
  volume  = {90},
  number  = {430},
  pages   = {773--795},
  year    = {1995},
  doi     = {10.1080/01621459.1995.10476572}
}

@article{kiyani2013,
  author  = {Kiyani, K. H. and Chapman, S. C. and Sahraoui, F. and Hnat, B. and Fauvarque, O. and Khotyaintsev, Yu. V.},
  title   = {Enhanced magnetic compressibility and isotropic scale invariance at sub-ion {Larmor} scales in solar wind turbulence},
  journal = {Astrophys. J.},
  volume  = {763},
  pages   = {10},
  year    = {2013},
  doi     = {10.1088/0004-637X/763/1/10}
}

@book{baumjohann1996,
  author    = {Baumjohann, W. and Treumann, R. A.},
  title     = {Basic Space Plasma Physics},
  publisher = {Imperial College Press},
  address   = {London},
  year      = {1996},
  doi       = {10.1142/P015}
}

@article{southwood1993,
  author  = {Southwood, D. J. and Kivelson, M. G.},
  title   = {Mirror instability: 1. {Physical} mechanism of linear instability},
  journal = {J. Geophys. Res.},
  volume  = {98},
  number  = {A6},
  pages   = {9181--9187},
  year    = {1993},
  doi     = {10.1029/92JA02837}
}

@book{davison1997,
  author    = {Davison, A. C. and Hinkley, D. V.},
  title     = {Bootstrap Methods and their Application},
  publisher = {Cambridge University Press},
  address   = {Cambridge},
  year      = {1997},
  doi       = {10.1017/CBO9780511802843}
}

@article{colburn1966,
  author  = {Colburn, D. S. and Sonett, C. P.},
  title   = {Discontinuities in the solar wind},
  journal = {Space Sci. Rev.},
  volume  = {5},
  number  = {4},
  pages   = {439--506},
  year    = {1966},
  doi     = {10.1007/BF00240575}
}

@article{Stasiewicz2007,
  author = {Stasiewicz, K.},
  title = {Acceleration of particles in space plasmas by nonlinear magnetosonic waves},
  journal = {Plasma Physics and Controlled Fusion},
  volume = {49},
  pages = {B621--B628},
  year = {2007},
  doi = {10.1088/0741-3335/49/12B/S58}
}

@article{Stasiewicz2004,
 title = {Theory and Observations of Slow-Mode Solitons in Space Plasmas},
  author = {Stasiewicz, K.},
  journal = {Phys. Rev. Lett.},
  volume = {93},
  issue = {12},
  pages = {125004},
  numpages = {4},
  year = {2004},
  doi = {10.1103/PhysRevLett.93.125004},
}

@article{Sonnerup1967,
   author = {{Sonnerup}, B.~U.~O. and {Cahill}, Jr., L.~J.},
        title = {Magnetopause Structure and Attitude from {Explorer 12} Observations},
      journal = {J. Geophys. Res.},
       volume = {72},
        pages = {171},
        year = {1967},
          doi = {10.1029/JZ072i001p00171},
}

@article{Lakhina2021,
AUTHOR = {Lakhina, Gurbax Singh and Singh, Satyavir and Rubia, Rajith and Devanandhan, Selvaraj},
TITLE = {Electrostatic Solitary Structures in Space Plasmas: Soliton Perspective},
JOURNAL = {Plasma},
VOLUME = {4},
YEAR = {2021},
NUMBER = {4},
PAGES = {681--731},
DOI = {10.3390/plasma4040035}
}

@article{Pickett2021,
author = {Pickett, J. S.},
title = {A Review of Electrostatic Solitary Wave Research From the {Cluster} Mission},
journal = {J. Geophys. Res. Space Phys.},
volume = {126},
number = {9},
year = {2021},
doi = {10.1029/2021JA029548},
}

@article{Stasiewicz2003,
   author = {{Stasiewicz}, K. and {Shukla}, P.~K. and {Gustafsson}, G. and {Buchert}, S. and {Lavraud}, B. and {Thid{\'e}}, B. and {K{\l}os}, Z.},
        title = "{Slow Magnetosonic Solitons Detected by the Cluster Spacecraft}",
      journal = {Phys. Rev. Lett.},
         year = 2003,
        month = feb,
       volume = {90},
       number = {8},
          eid = {085002},
        pages = {085002},
          doi = {10.1103/PhysRevLett.90.085002},
}

@article{Torrence1998,
   author = "Christopher Torrence and Gilbert P. Compo",
      title = "A Practical Guide to Wavelet Analysis",
      journal = "Bull. Am. Meteorol. Soc.",
      volume = "79",
      number = "1",
      pages= "61 - 78",
      year = "1998",
      doi = "10.1175/1520-0477(1998)079<0061:APGTWA>2.0.CO;2",
}

@article{Khusroo2015,
  author = {{Khusroo}, Murchana and {Bora}, Madhurjya P.},
        title = "{Solitary structures with ion and electron thermal anisotropy}",
      journal = {Plasma Phys. Control. Fusion},
       volume = {57},
       number = {11},
          eid = {115005},
        pages = {115005},
        year = {2015},
        doi = {10.1088/0741-3335/57/11/115005},
}

@article{Bora2019,
  title = {Modeling aperiodic magnetospheric oscillations},
  author = {Khusroo, Murchana and Bora, Madhurjya P.},
  journal = {Phys. Rev. E},
  volume = {99},
  issue = {1},
  pages = {013205},
  numpages = {11},
  year = {2019},
  doi = {10.1103/PhysRevE.99.013205},
}

@article{Welch1967,
  author  = {Welch, Peter D.},
  title   = {The Use of Fast {Fourier} Transform for the Estimation of Power Spectra: 
             A Method Based on Time Averaging Over Short, Modified Periodograms},
  journal = {IEEE Trans. Audio Electroacoustics.},
  volume  = {AU-15},
  number  = {2},
  pages   = {70--73},
  year    = {1967},
  doi     = {10.1109/TAU.1967.1161901}
}

@article{Stasiewicz2006,
  author  = {Stasiewicz, Krister},
  title   = {Heating of the solar corona by dissipative {Alfv{\'e}n} solitons},
  journal = {Phys. Rev. Lett.},
  volume  = {96},
  pages   = {175003},
  year    = {2006},
  doi     = {10.1103/PhysRevLett.96.175003}
}

@article{RICHARDSON2011,
author = {John D. Richardson},
title = {Shocks and sheaths in the heliosphere},
journal = {J. Atmos. Sol.-Terr. Phys.},
volume = {73},
number = {11},
pages = {1385-1389},
year = {2011},
doi = {10.1016/j.jastp.2010.06.005},
}

@article{khusroo2026,
  author    = {Khusroo, Murchana and Yimnasangla},
  title     = {An Observational Framework for the Identification of Magnetosonic Solitary Structures in Space Plasma Environment},
  journal   = {Discover Space},
  publisher = {Springer Nature},
  year      = {2026},
  note      = {Springer Nature, in press; arXiv:2602.22614}
}

@article{kasper2006,
  author  = {Kasper, J. C. and Lazarus, A. J. and Steinberg, J. T. and Ogilvie, K. W. and Szabo, A.},
  title   = {Physics-based tests to identify the accuracy of solar wind ion measurements: A case study with the {Wind} {Faraday} Cups},
  journal = {Journal of Geophysical Research: Space Physics},
  volume  = {111},
  year    = {2006},
  doi     = {10.1029/2005JA011442}
}

@misc{nose2015,
  author       = {Nos{\'e}, M. and Iyemori, T. and Sugiura, M. and Kamei, T.},
  title        = {Geomagnetic {Dst} index},
  howpublished = {World Data Center for Geomagnetism, Kyoto},
  year         = {2015},
  doi          = {10.17593/14515-74000}
}

@article{matzka2021,
  author  = {Matzka, J. and Stolle, C. and Yamazaki, Y. and Bronkalla, O. and Morschhauser, A.},
  title   = {The Geomagnetic {Kp} Index and Derived Indices of Geomagnetic Activity},
  journal = {Space Weather},
  volume  = {19},
  year    = {2021},
  doi     = {10.1029/2020SW002641}
}

@article{kilpua2017,
  author  = {Kilpua, E. and Koskinen, H. E. J. and Pulkkinen, T. I.},
  title   = {Coronal mass ejections and their sheath regions in interplanetary space},
  journal = {Living Reviews in Solar Physics},
  volume  = {14},
  pages   = {5},
  year    = {2017},
  doi     = {10.1007/s41116-017-0009-6}
}

@article{tsurutani2011,
  author  = {Tsurutani, B. T. and Lakhina, G. S. and Verkhoglyadova, O. P. and Echer, E. and Guarnieri, F. L. and Narita, Y. and Constantinescu, D. O.},
  title   = {Magnetosheath and heliosheath mirror mode structures, interplanetary magnetic decreases, and linear magnetic decreases: Differences and distinguishing features},
  journal = {Journal of Geophysical Research},
  volume  = {116},
  year    = {2011},
  doi     = {10.1029/2010JA015913}
}

@article{schwartz1992,
  author  = {Schwartz, S. J. and Burgess, D. and Wilkinson, W. P. and Kessel, R. L. and Dunlop, M. and L{\"u}hr, H.},
  title   = {Observations of short large-amplitude magnetic structures at a quasi-parallel shock},
  journal = {Journal of Geophysical Research},
  volume  = {97},
  number  = {A4},
  pages   = {4209--4227},
  year    = {1992},
  doi     = {10.1029/91JA02581}
}

@incollection{sonnerup1998,
  author    = {Sonnerup, B. U. {\"O}. and Scheible, M.},
  title     = {Minimum and Maximum Variance Analysis},
  booktitle = {Analysis Methods for Multi-Spacecraft Data},
  editor    = {Paschmann, G. and Daly, P. W.},
  series    = {ISSI Scientific Reports},
  number    = {SR-001},
  publisher = {ESA Publications Division},
  address   = {Noordwijk},
  pages     = {185--220},
  year      = {1998}
}

@article{leamon1998,
  author  = {Leamon, R. J. and Smith, C. W. and Ness, N. F. and Matthaeus, W. H. and Wong, H. K.},
  title   = {Observational constraints on the dynamics of the interplanetary magnetic field dissipation range},
  journal = {Journal of Geophysical Research},
  volume  = {103},
  number  = {A3},
  pages   = {4775--4787},
  year    = {1998},
  doi     = {10.1029/97JA03394}
}

@article{alexandrova2013,
  author  = {Alexandrova, O. and Chen, C. H. K. and Sorriso-Valvo, L. and Horbury, T. S. and Bale, S. D.},
  title   = {Solar Wind Turbulence and the Role of Ion Instabilities},
  journal = {Space Science Reviews},
  volume  = {178},
  pages   = {101--139},
  year    = {2013},
  doi     = {10.1007/s11214-013-0004-8}
}

@article{hasegawa1969,
  author  = {Hasegawa, A.},
  title   = {Drift Mirror Instability in the Magnetosphere},
  journal = {Physics of Fluids},
  volume  = {12},
  pages   = {2642--2650},
  year    = {1969},
  doi     = {10.1063/1.1692407}
}

@article{lepping1995,
  author  = {Lepping, R. P. and Acu{\~n}a, M. H. and Burlaga, L. F. and Farrell, W. M. and Slavin, J. A. and Schatten, K. H. and others},
  title   = {The {WIND} Magnetic Field Investigation},
  journal = {Space Science Reviews},
  volume  = {71},
  pages   = {207--229},
  year    = {1995},
  doi     = {10.1007/BF00751330}
}

@article{ogilvie1995,
  author  = {Ogilvie, K. W. and Chornay, D. J. and Fritzenreiter, R. J. and Hunsaker, F. and Keller, J. and Lobell, J. and others},
  title   = {{SWE}, a Comprehensive Plasma Instrument for the {WIND} Spacecraft},
  journal = {Space Science Reviews},
  volume  = {71},
  pages   = {55--77},
  year    = {1995},
  doi     = {10.1007/BF00751326}
}

@article{taylor1938,
  author  = {Taylor, G. I.},
  title   = {The Spectrum of Turbulence},
  journal = {Proceedings of the Royal Society of London A},
  volume  = {164},
  pages   = {476--490},
  year    = {1938},
  doi     = {10.1098/rspa.1938.0032}
}

@article{schwarz1978,
  author  = {Schwarz, G.},
  title   = {Estimating the Dimension of a Model},
  journal = {The Annals of Statistics},
  volume  = {6},
  number  = {2},
  pages   = {461--464},
  year    = {1978},
  doi     = {10.1214/aos/1176344136}
}

@article{tsurutani1988,
  author  = {Tsurutani, B. T. and Gonzalez, W. D. and Tang, F. and Akasofu, S. I. and Smith, E. J.},
  title   = {Origin of interplanetary southward magnetic fields responsible for major magnetic storms near solar maximum (1978--1979)},
  journal = {Journal of Geophysical Research},
  volume  = {93},
  number  = {A8},
  pages   = {8519--8531},
  year    = {1988},
  doi     = {10.1029/JA093iA08p08519}
}

@article{hellinger2006,
  author  = {Hellinger, P. and Tr{\'a}vn{\'i}{\v{c}}ek, P. and Kasper, J. C. and Lazarus, A. J.},
  title   = {Solar wind proton temperature anisotropy: Linear theory and {WIND/SWE} observations},
  journal = {Geophys. Res. Lett.},
  volume  = {33},
  year    = {2006},
  doi     = {10.1029/2006GL025925}
}

@article{virtanen2020,
  author  = {Virtanen, P. and Gommers, R. and Oliphant, T. E. and others},
  title   = {{SciPy} 1.0: fundamental algorithms for scientific computing in {Python}},
  journal = {Nat. Methods},
  volume  = {17},
  pages   = {261--272},
  year    = {2020},
  doi     = {10.1038/s41592-019-0686-2}
}

@article{schreiber1996,
  author  = {Schreiber, T. and Schmitz, A.},
  title   = {Improved surrogate data for nonlinearity tests},
  journal = {Phys. Rev. Lett.},
  volume  = {77},
  number  = {4},
  pages   = {635--638},
  year    = {1996},
  doi     = {10.1103/PhysRevLett.77.635}
}

@article{theiler1992,
  author  = {Theiler, J. and Eubank, S. and Longtin, A. and Galdrikian, B. and Farmer, J. D.},
  title   = {Testing for nonlinearity in time series: the method of surrogate data},
  journal = {Physica D},
  volume  = {58},
  pages   = {77--94},
  year    = {1992},
  doi     = {10.1016/0167-2789(92)90102-S}
}

@incollection{schwartz1998,
  author    = {Schwartz, S. J.},
  title     = {Shock and Discontinuity Normals, {Mach} Numbers, and Related Parameters},
  booktitle = {Analysis Methods for Multi-Spacecraft Data},
  editor    = {Paschmann, G. and Daly, P. W.},
  series    = {ISSI Scientific Reports},
  number    = {SR-001},
  publisher = {ESA Publications Division},
  address   = {Noordwijk},
  pages     = {249--270},
  year      = {1998}
}

@article{stasiewicz2004grl,
  author  = {Stasiewicz, K.},
  title   = {Reinterpretation of mirror modes as trains of slow magnetosonic solitons},
  journal = {Geophys. Res. Lett.},
  volume  = {31},
  year    = {2004},
  doi     = {10.1029/2004GL021282}
}

@article{stasiewicz2009,
  author  = {Stasiewicz, K. and Cheng, C. Z.},
  title   = {Modelling of mirror mode structures as propagating slow magnetosonic solitons},
  journal = {Ann. Geophys.},
  volume  = {27},
  number  = {12},
  pages   = {4379--4389},
  year    = {2009},
  doi     = {10.5194/angeo-27-4379-2009}
}

@article{kumar2025swis,
  author  = {Kumar, Abhishek and others},
  title   = {One year of {ASPEX-SWIS} operation -- Characteristic features, observations and science potential},
  journal = {arXiv e-prints},
  year    = {2025},
  note    = {arXiv:2507.17523}
}

@article{owen2020swa,
  author  = {Owen, C. J. and others},
  title   = {The {Solar Orbiter} {Solar Wind Analyser} ({SWA}) suite},
  journal = {Astron. Astrophys.},
  volume  = {642},
  year    = {2020},
  doi     = {10.1051/0004-6361/201937259}
}

@misc{louarn2026,
  author       = {Louarn, P. and others},
  title        = {The Solar Wind at `short scales': Observations at second and sub-second cadences with {PAS/SWA}},
  howpublished = {EGU General Assembly 2026, EGU26-21760},
  year         = {2026},
  doi          = {10.5194/egusphere-egu26-21760}
}

@article{pollock2016,
  author  = {Pollock, C. and others},
  title   = {Fast Plasma Investigation for {Magnetospheric Multiscale}},
  journal = {Space Sci. Rev.},
  volume  = {199},
  pages   = {331--406},
  year    = {2016},
  doi     = {10.1007/s11214-016-0245-4}
}

@article{klein2023,
  author  = {Klein, K. G. and Spence, H. and Alexandrova, O. and others},
  title   = {{HelioSwarm}: A Multipoint, Multiscale Mission to Characterize Turbulence},
  journal = {Space Sci. Rev.},
  volume  = {219},
  pages   = {74},
  year    = {2023},
  doi     = {10.1007/s11214-023-01019-0}
}

@article{pokhotelov2005,
  author  = {Pokhotelov, O. A. and Balikhin, M. A. and Sagdeev, R. Z. and Treumann, R. A.},
  title   = {Comment on ``{Theory} and Observations of Slow-Mode Solitons in Space Plasmas''},
  journal = {Phys. Rev. Lett.},
  volume  = {95},
  pages   = {129501},
  year    = {2005},
  doi     = {10.1103/PhysRevLett.95.129501}
}

@article{stasiewicz2005reply,
  author  = {Stasiewicz, K.},
  title   = {Stasiewicz Reply},
  journal = {Phys. Rev. Lett.},
  volume  = {95},
  pages   = {129502},
  year    = {2005},
  doi     = {10.1103/PhysRevLett.95.129502}
}

@article{hau2005,
  author  = {Hau, L.-N. and Wang, B.-J. and Teh, W.-L.},
  title   = {Slow mode waves and mirror instability in gyrotropic {Hall} magnetohydrodynamic model},
  journal = {Phys. Plasmas},
  volume  = {12},
  pages   = {122904},
  year    = {2005},
  doi     = {10.1063/1.2141931}
}

@article{passot2006,
  author  = {Passot, T. and Sulem, P. L.},
  title   = {A fluid model with finite {Larmor} radius effects for mirror mode dynamics},
  journal = {J. Geophys. Res.},
  volume  = {111},
  year    = {2006},
  doi     = {10.1029/2005JA011425}
}

@article{alalahti2018,
  author  = {Ala-Lahti, M. M. and Kilpua, E. K. J. and Dimmock, A. P. and Osmane, A. and Pulkkinen, T. and Sou{\v{c}}ek, J.},
  title   = {Statistical analysis of mirror mode waves in sheath regions driven by interplanetary coronal mass ejection},
  journal = {Ann. Geophys.},
  volume  = {36},
  pages   = {793--808},
  year    = {2018},
  doi     = {10.5194/angeo-36-793-2018}
}

@article{perrone2016,
  author  = {Perrone, D. and Alexandrova, O. and Mangeney, A. and Maksimovic, M. and Lacombe, C. and Rakoto, V. and Kasper, J. C. and Jovanovic, D.},
  title   = {Compressive coherent structures at ion scales in the slow solar wind},
  journal = {Astrophys. J.},
  volume  = {826},
  pages   = {196},
  year    = {2016},
  doi     = {10.3847/0004-637X/826/2/196}
}

@article{yang2025,
  author  = {Yang, Y. and Horbury, T. S. and Trotta, D. and Matteini, L. and Wang, J. H. and others},
  title   = {Ion-scale solitary structures in the solar wind observed by {Solar Orbiter} and {Parker Solar Probe}},
  journal = {Astrophys. J. Lett.},
  volume  = {994},
  number  = {1},
  year    = {2025},
  doi     = {10.3847/2041-8213/ae173a}
}

@article{kilpua2013,
  author  = {Kilpua, E. K. J. and Hietala, H. and Koskinen, H. E. J. and Fontaine, D. and Turc, L.},
  title   = {Magnetic field and dynamic pressure {ULF} fluctuations in coronal-mass-ejection-driven sheath regions},
  journal = {Ann. Geophys.},
  volume  = {31},
  pages   = {1559--1567},
  year    = {2013},
  doi     = {10.5194/angeo-31-1559-2013}
}

@article{stasiewicz2008,
  author  = {Stasiewicz, K. and Ekeberg, J.},
  title   = {Dispersive {MHD} waves and alfvenons in charge non-neutral plasmas},
  journal = {Nonlin. Processes Geophys.},
  volume  = {15},
  pages   = {681--693},
  year    = {2008},
  doi     = {10.5194/npg-15-681-2008}
}

@article{horne2007,
  author  = {Horne, R. B. and Thorne, R. M. and Glauert, S. A. and Meredith, N. P. and Pokhotelov, D. and Santol{\'i}k, O.},
  title   = {Electron acceleration in the {Van Allen} radiation belts by fast magnetosonic waves},
  journal = {Geophys. Res. Lett.},
  volume  = {34},
  year    = {2007},
  doi     = {10.1029/2007GL030267}
}

@article{mozer2015,
  author  = {Mozer, F. S. and Agapitov, O. V. and Artemyev, A. and Drake, J. F. and Krasnoselskikh, V. and Lejosne, S. and Vasko, I.},
  title   = {Time domain structures: What and where they are, what they do, and how they are made},
  journal = {Geophys. Res. Lett.},
  volume  = {42},
  pages   = {3627--3638},
  year    = {2015},
  doi     = {10.1002/2015GL063946}
}

@article{stasiewicz2022,
  author  = {Stasiewicz, K. and {K{\l}os}, Z.},
  title   = {Fine structure and motion of the bow shock and particle energisation mechanisms inferred from {Magnetospheric Multiscale} ({MMS}) observations},
  journal = {Ann. Geophys.},
  volume  = {40},
  pages   = {315--325},
  year    = {2022},
  doi     = {10.5194/angeo-40-315-2022}
}

@article{brunocarbone2013,
  author  = {Bruno, R. and Carbone, V.},
  title   = {The solar wind as a turbulence laboratory},
  journal = {Living Rev. Sol. Phys.},
  volume  = {10},
  pages   = {2},
  year    = {2013},
  doi     = {10.12942/lrsp-2013-2}
}

@article{richardsoncane1995,
  author  = {Richardson, I. G. and Cane, H. V.},
  title   = {Regions of abnormally low proton temperature in the solar wind (1965--1991) and their association with ejecta},
  journal = {J. Geophys. Res.},
  volume  = {100},
  number  = {A12},
  pages   = {23397--23412},
  year    = {1995},
  doi     = {10.1029/95JA02684}
}

@article{genot2009,
  author  = {G{\'e}not, V. and Budnik, E. and Hellinger, P. and Passot, T. and Belmont, G. and Tr{\'a}vn{\'i}{\v{c}}ek, P. M. and Sulem, P.-L. and Lucek, E. and Dandouras, I.},
  title   = {Mirror structures above and below the linear instability threshold: {Cluster} observations, fluid model and hybrid simulations},
  journal = {Ann. Geophys.},
  volume  = {27},
  number  = {2},
  pages   = {601--615},
  year    = {2009},
  doi     = {10.5194/angeo-27-601-2009}
}

@article{case2020spc,
  author  = {Case, A. W. and Kasper, J. C. and Stevens, M. L. and Korreck, K. E. and Paulson, K. and others},
  title   = {The {Solar Probe Cup} on the {Parker Solar Probe}},
  journal = {Astrophys. J. Suppl. Ser.},
  volume  = {246},
  number  = {2},
  pages   = {43},
  year    = {2020},
  doi     = {10.3847/1538-4365/ab5a7b}
}

@article{livi2022span,
  author  = {Livi, R. and Larson, D. E. and Kasper, J. C. and Abiad, R. and Case, A. W. and others},
  title   = {The {Solar Probe ANalyzer--Ions} on the {Parker Solar Probe}},
  journal = {Astrophys. J.},
  volume  = {938},
  number  = {2},
  pages   = {138},
  year    = {2022},
  doi     = {10.3847/1538-4357/ac93f5}
}

@book{westfall1993,
  author    = {Westfall, P. H. and Young, S. S.},
  title     = {Resampling-Based Multiple Testing: Examples and Methods for $p$-Value Adjustment},
  publisher = {Wiley},
  address   = {New York},
  year      = {1993},
  isbn      = {978-0-471-55761-6}
}

@article{verscharen2019,
  author  = {Verscharen, D. and Klein, K. G. and Maruca, B. A.},
  title   = {The multi-scale nature of the solar wind},
  journal = {Living Reviews in Solar Physics},
  volume  = {16},
  pages   = {5},
  year    = {2019},
  doi     = {10.1007/s41116-019-0021-0}
}

@article{marsch2006,
  author  = {Marsch, E.},
  title   = {Kinetic physics of the solar corona and solar wind},
  journal = {Living Reviews in Solar Physics},
  volume  = {3},
  pages   = {1},
  year    = {2006},
  doi     = {10.12942/lrsp-2006-1}
}

@article{schwenn2006,
  author  = {Schwenn, R.},
  title   = {Space weather: The solar perspective},
  journal = {Living Reviews in Solar Physics},
  volume  = {3},
  pages   = {2},
  year    = {2006},
  doi     = {10.12942/lrsp-2006-2}
}

\end{document}